%% file: procrustesExpressivity.tex
\documentclass[a4paper,10pt]{article}

\usepackage[T1]{fontenc}
\usepackage[utf8]{inputenc} 
\usepackage{microtype}
\usepackage{lmodern}
\usepackage{setspace}
\usepackage[
  a4paper,
  left=2.5cm,
  right=2.5cm,
  top=2cm,
  bottom=2cm
]{geometry}

\usepackage{amsmath,amssymb,amsthm}
\usepackage{mathtools}
\usepackage{bm}
\usepackage{dsfont}
\usepackage[bbgreekl]{mathbbol}
\usepackage{siunitx}
\usepackage{xcolor}

\usepackage{array}
\usepackage{booktabs}
\usepackage{multirow}
\usepackage{tabularx}
\usepackage{enumitem}
\newcolumntype{M}[1]{>{\raggedleft\arraybackslash}m{#1}}

\usepackage{graphicx}
\usepackage[export]{adjustbox}
\usepackage{wrapfig}
\usepackage{afterpage}
\usepackage{algorithm}
\usepackage{algpseudocode}
\usepackage[labelformat=simple]{subcaption} 

\usepackage{tikz}
\usetikzlibrary{
  3d,
  arrows.meta,
  calc,
  decorations.markings,
  decorations.pathmorphing,
  decorations.pathreplacing,
  hobby,
  intersections,
  matrix,
  patterns,
  positioning,
  shapes,
  spy
}
\usepackage{pgfplots}
\usepackage{pgfplotstable}
\usepgfplotslibrary{
  fillbetween,
  groupplots,
  patchplots,
  polar,
  units
}
\pgfplotsset{
  compat=1.18,
  samples=1000,
  every axis/.append style={
    font=\large,
    line width=1pt,
    tick style={line width=0.8pt}
  }
}

\usepackage{cite}
\usepackage[hidelinks]{hyperref}
\usepackage{hypcap}

\input{commands.tex}

\makeatletter

\newcommand{\XXint}[3]{{%
  \setbox0=\hbox{$#1{#2#3}{\int}$}%
  \vcenter{\hbox{$#2#3$}}\kern-.5\wd0
}}

\makeatother

\newcommand{\GLp}{\textrm{GL}_+(3)}
\newcommand{\SO}{\textrm{SO}(3)}
\newcommand{\symmetrygroup}{\textrm{H}}
\newcommand{\cof}{\operatorname{cof}}

\theoremstyle{plain}
\newtheorem{thm}{Theorem}[section]
\newtheorem{lem}[thm]{Lemma}
\newtheorem{prop}[thm]{Proposition}
\newtheorem{cor}[thm]{Corollary}

\theoremstyle{definition}

\theoremstyle{remark}

\numberwithin{equation}{section}

\usepackage{authblk}
\title{Procrustes atoms: Structure-preserving approximation\\ of objective polyconvex hyperelasticity}
\author[1,2,3,*]{Matti Schneider}
\affil[1]{Institute of Engineering Mathematics, University of Duisburg--Essen, Essen, Germany}
\affil[2]{Center for Nanointegration Duisburg--Essen (CENIDE), Duisburg--Essen, Germany}
\affil[3]{Fraunhofer Institute for Industrial Mathematics ITWM, Kaiserslautern, Germany}
\affil[*]{Correspondence: \href{mailto:matti.schneider@uni-due.de}{\texttt{matti.schneider@uni-due.de}}}
\date{\today}

\begin{document}
\maketitle

\begin{abstract}
\noindent
We introduce Procrustes atoms as finite building blocks for objective polyconvex hyperelastic models. The atoms are obtained by maximizing affine functions of the deformation gradient, its cofactor, and its determinant over the rotation group. This construction preserves convexity and objectivity and admits an explicit numerical evaluation. We prove that finite Procrustes architectures can approximate arbitrary objective polyconvex energies that admit a finite convex representation, without assuming isotropy.\\
Smooth variants approximate both the strain energy and the associated first Piola--Kirchhoff stress uniformly on compact sets, even when the selected convex lift in minor space is not differentiable. We further develop mechanically normalized finite lifts whose physical pullbacks are globally non-negative and constitutively coercive, vanish exactly on the rotation group, and possess a stress-free reference configuration. Any self-adjoint positive-definite linear elastic stiffness can be prescribed independently of the target finite-strain response without reducing physical $C^1_{\mathrm{loc}}$ expressivity. Thus, the reference stiffness determines the infinitesimal response but does not identify the nonlinear material law within the class considered here.

\end{abstract}
%

\section{Introduction}
\label{sec:intro}

\subsection{State of the art}
\label{sec:intro_state}

Hyperelastic constitutive models describe elastic solids at finite strains through a stored energy function and derive the stress response from its derivative with respect to the deformation gradient~\cite{TruesdellNoll2004FieldTheories,Ogden1984NonlinearElasticity,Ciarlet1988Elasticity,MarsdenHughes1994Elasticity,GurtinFriedAnand2010Continua}. Such models are central to nonlinear finite element simulations and computational homogenization, where repeated evaluations of the energy, stress, and frequently the material tangent may dominate the computational cost. This issue is particularly pronounced for multiscale materials whose effective response is obtained from nonlinear microscopic boundary value problems~\cite{KabelBoehlkeSchneider2014LargeDeformations,FritzenKunc2018DataDrivenHomogenization,KuncFritzen2019FiniteStrainHomogenization,KuncFritzen2020ManyScaleHomogenization,NguyenThanhEtAl2020SurrogateHomogenization}. These applications motivate flexible constitutive surrogates which preserve the underlying mechanical structure while remaining suitable for efficient differentiation and numerical implementation.\\
From the variational perspective, a hyperelastic energy must possess sufficient stability and growth properties to support well-posed boundary value problems. Morrey introduced quasiconvexity as the appropriate multidimensional convexity condition for weak lower semicontinuity~\cite{Morrey1952Quasiconvexity}. Since quasiconvexity is generally difficult to verify directly, Ball introduced polyconvexity as a tractable sufficient condition based on convexity with respect to the minors of the deformation gradient~\cite{Ball1976Polyconvexity}. Together with suitable coercivity and boundary conditions, polyconvexity supports existence results in nonlinear elasticity~\cite{Ball1976Polyconvexity,Ciarlet1988Elasticity,Dacorogna2008DirectMethods}. Broader theories accommodate weak diffeomorphisms, cavitation, fracture, and constitutive structures beyond polyconvexity~\cite{GiaquintaModicaSoucek1989WeakDiffeomorphisms,MuellerSpector1995Cavitation,HenaoMoraCorral2010Cavitation,Schneider2017BeyondPolyconvexity}. Nevertheless, polyconvexity remains among the most explicit nonlinear stability conditions that can be enforced and preserved by finite approximation architectures.\\
Classical hyperelastic modeling incorporates objectivity and material symmetry through invariant representations and structural tensors~\cite{Spencer1971Invariants,TruesdellNoll2004FieldTheories,Ogden1984NonlinearElasticity,Olive2019SymmetryClasses}. Polyconvex energies have been developed for near-incompressible, transversely isotropic, orthotropic, crystallographic, and biological materials~\cite{HartmannNeff2003PolynomialPolyconvexity,SchroederNeff2003TransverseIsotropy,ItskovAksel2004AnisotropicPolyconvexity,BalzaniEtAl2006SoftTissues,SchroederNeffEbbing2008AnisotropicPolyconvexity}. For isotropic energies, polyconvexity may be characterized through suitable symmetric representations of singular values or principal invariants~\cite{Ball1984Differentiability,Mielke2005IsotropicPolyconvexity,WiedemannPeter2026IsotropicPolyconvexity,LewisSendov2005SingularValuesI}. These analytical constructions preserve selected mechanical properties exactly, but their functional form and material symmetry class must typically be specified before calibration. This restriction becomes significant when complex effective responses are inferred from experiments or computational homogenization.\\
Data-driven constitutive modeling replaces prescribed functional forms by flexible representations learned from measurements or high-fidelity simulations. Model-free methods operate directly on material data and physical constraints, whereas model-based approaches identify constitutive functions that can subsequently be evaluated in conventional finite element or multiscale solvers~\cite{KirchdoerferOrtiz2016DataDriven,StoeckerEtAl2024DataDrivenComparison}. Energy-based approaches include constitutive artificial neural networks, automated model discovery, neural homogenization surrogates, and micromechanics-inspired material networks~\cite{LinkaEtAl2021CANN,FlaschelKumarDeLorenzis2021EUCLID,LinkaKuhl2023ModelDiscovery,NguyenThanhEtAl2020SurrogateHomogenization,GajekSchneiderBoehlke2020DeepMaterialNetworks}. Reviews and comparative studies emphasize physical admissibility, interpretability, data efficiency, extrapolation, verification, and validation as central challenges of learned constitutive models~\cite{LindenEtAl2023Hyperelasticity,DornheimEtAl2024Review,TacEtAl2024Benchmarks,FuhgEtAl2024ConstitutiveReview}.\\
A constitutive potential is particularly useful in machine learning because automatic differentiation produces energetically consistent stresses and, under sufficient regularity, material tangents required by implicit solvers~\cite{RotheHartmann2015AutomaticDifferentiation}. Derivative-aware strategies additionally control stresses or thermodynamic forces through Sobolev training and structured potential formulations~\cite{VlassisSun2021SobolevTraining,MasiEtAl2021TANN,MasiStefanou2022MultiscaleTANN}. The same principle extends beyond isothermal hyperelasticity to constitutive theories with thermal variables, internal variables, and dissipation~\cite{ColemanNoll1963Thermodynamics,ColemanGurtin1967InternalVariables,HalphenNguyen1975GeneralizedStandardMaterials,FuhgEtAl2024Thermoelasticity}. The present work remains restricted to isothermal hyperelasticity, but this broader potential-based perspective highlights that approximation quality must be assessed not only for a constitutive potential but also for the observable forces generated by its derivatives.\\
The distinction between a physical energy and its ambient representation becomes particularly important when constitutive models are identified from indirect data. EUCLID identifies constitutive expressions from displacement and reaction-force measurements, while NN-EUCLID and Bayesian-EUCLID extend this strategy to neural and probabilistic model discovery without requiring local stress labels~\cite{FlaschelKumarDeLorenzis2021EUCLID,ThakolkaranEtAl2022NNEUCLID,JoshiEtAl2022BayesianEUCLID}. Related approaches infer constitutive laws from scarce displacement and force data or map full-field observations to admissible strain-energy functions~\cite{LindenEtAl2025DualStage,MoonEtAl2025ScarceData,FlaschelLiuKuhl2026NeuralOperators}. Such observations constrain energies and stresses along realizable deformation paths, but they do not directly identify an ambient representation in directions transverse to the set of physical states. The decisive approximation quantities are therefore the physical energy and its constitutive derivatives rather than the parameters or derivatives of an arbitrarily selected ambient extension.\\
Physics-augmented constitutive networks encode mechanical requirements directly into their variables, activation functions, or architecture. Input-convex neural networks represent flexible scalar functions that are convex in prescribed input variables~\cite{AmosXuKolter2017ICNN}. Applied to the deformation gradient, its cofactor, and its determinant, this principle leads to neural polyconvex energies; rectification and integral-representation approaches provide related constructions for isotropic and anisotropic materials~\cite{KleinEtAl2022PolyconvexNN,ChenGuilleminot2022Rectification}. Invariant-based architectures additionally incorporate objectivity and selected material symmetries, while related models enforce normalization, coercive growth, or parametric dependence through analytical corrections and partially input-convex networks~\cite{KleinRothValizadehWeeger2023Parametrized,LindenEtAl2023Hyperelasticity,Klein2025PolyconvexNeuralNetworks}. Recent anisotropic polyconvex architectures use triclinic invariants, group symmetrization, and integrity or functional bases for finite material symmetry groups~\cite{KleinEtAl2026AnisotropicAdvances}. Constitutive artificial neural networks and input-convex Kolmogorov--Arnold networks provide alternative interpretable or convex approximation architectures~\cite{LinkaEtAl2021CANN,LinkaKuhl2023ModelDiscovery,LiuEtAl2025KAN,Thakolkaran2025ICKAN}. These approaches demonstrate that selected mechanical conditions can be encoded exactly, but they do not establish a representation of arbitrary finite objective convex lifts or physical stress convergence without differentiability of the target lift.\\
The convexity constraint in such architectures acts on an ambient representation rather than directly on the physical energy. More precisely, a model formulated in terms of the deformation gradient, its cofactor, and its determinant represents a convex function on a domain of formally independent minor variables, whereas physically realizable data occupy only the nonlinear minor manifold. Training data therefore determine the model through its restriction to physical states and, when derivative information is available, through projected derivatives along that manifold. Additional ambient conditions such as non-negativity, normalization, growth, differentiability, or symmetry constrain off-manifold behavior as well~\cite{KleinEtAl2022PolyconvexNN,LindenEtAl2023Hyperelasticity,KleinRothValizadehWeeger2023Parametrized,Klein2025PolyconvexNeuralNetworks}. Since a physical polyconvex energy generally possesses many convex lifts with different ambient properties, the selected lift is a latent constitutive representation and its architecture is part of the model rather than a neutral reformulation of the physical function.\\
Universal approximation provides a natural criterion for assessing the restrictions imposed by a constitutive architecture. Classical results establish the density of feedforward neural networks in spaces of continuous functions and, under additional assumptions, the simultaneous approximation of functions and derivatives~\cite{Cybenko1989UniversalApproximation,Hornik1991ApproximationCapabilities,LeshnoEtAl1993NonpolynomialActivation,Pinkus1999ApproximationTheory}. Approximation under group actions has been studied for equivariant networks, invariant mappings, and Reynolds operators~\cite{CohenWelling2016GroupEquivariant,KondorTrivedi2018CompactGroups,Yarotsky2022InvariantMaps,SannaiKawanoKumagai2024ReynoldsNetworks}. These general results do not by themselves preserve the convex lift required for polyconvexity. Conversely, universal approximation of objective isotropic polyconvex energies has recently been established through signed-singular-value representations~\cite{GeukenEtAl2025IsotropicUAT,GeukenEtAl2026IsotropicCriteria}. The general objective case without isotropy, particularly the simultaneous approximation of physical energy and stress, requires a different structure.\\
A further difficulty arises from the convex lift itself. Every finite convex function on an open convex domain is the supremum of its affine minorants~\cite{Rockafellar1970ConvexAnalysis}, and finite maxima of such minorants form elementary convex approximation architectures related to max-affine and GroupMax networks~\cite{Warin2024GroupMax}. For a polyconvex energy, however, the convex lift is not unique, and its ambient regularity need not agree with the regularity of the physical energy. Bevan analyzed the largest convex representative, also called the Busemann representative, and the regularity of convex representatives of polyconvex functions~\cite{Bevan2006ConvexRepresentatives}. More strikingly, a $C^{1,1}$ polyconvex function may possess no differentiable convex representative~\cite{Bevan2003NondifferentiableLift}. Thus, requiring a differentiable target lift would exclude physically smooth polyconvex energies. Convex subgradient convergence offers an alternative, but the mechanically relevant stress must still be identified after restriction to the minor manifold.\\
What is missing is an explicit finite architecture whose elementary building blocks preserve objectivity and convexity simultaneously, generate arbitrary finite objective convex lifts, admit analytic approximation, and approximate the physical energy together with its first Piola--Kirchhoff stress even when the selected convex lift is not differentiable. Orbit maximization is known from group-invariant max filtering, where max filters provide invariant features and may separate group orbits~\cite{CahillEtAl2025GroupInvariantMaxFiltering}. The present work instead applies orbit maximization to affine minorants on the lifted minor space, thereby preserving both ambient convexity and the global minorant property. The rotation-constrained Procrustes problem makes this construction explicitly evaluable~\cite{Schonemann1966Procrustes,Wahba1965SatelliteAttitude,Kabsch1976BestRotation,Davenport1968Rotations,LawrenceBernalWitzgall2019Kabsch}, while convex minorant theory provides the representation and approximation mechanism. The resulting architectures additionally permit exact mechanical normalization and an arbitrary self-adjoint positive-definite reference stiffness without restricting physical $C^1_{\mathrm{loc}}$ expressivity. Consequently, the infinitesimal stiffness does not identify the finite-strain constitutive law within the approximation class considered here.

\subsection{Contributions}
\label{sec:intro_contributions}

We introduce Procrustes atoms as finite objective convex building blocks on the lifted minor space. Starting from an affine function of the deformation gradient, its cofactor, and its determinant, objectivity is enforced by maximization over the spatial rotation group. Max-over-orbit features are known from group-invariant learning~\cite{CahillEtAl2025GroupInvariantMaxFiltering}; the Procrustes construction applies this mechanism to affine minorants and thereby preserves both ambient convexity and the global minorant property. The resulting atom reduces to the determinant-constrained orthogonal Procrustes problem, whose singular-value formula and Davenport eigenvalue representation permit explicit numerical evaluations~\cite{Schonemann1966Procrustes,Wahba1965SatelliteAttitude,Kabsch1976BestRotation,Davenport1968Rotations,LawrenceBernalWitzgall2019Kabsch}. In contrast to invariant-based constitutive representations, the construction does not require a prescribed integrity basis, and in contrast to Haar symmetrization, it does not involve a group integral~\cite{Spencer1971Invariants,EckerKolev2024HaarMeasure}.\\
The construction leads to a representation theorem rather than only to a mechanically admissible ansatz. Orbit maximization preserves every affine minorant of an objective convex target, whereas the identity rotation ensures that the corresponding Procrustes atom dominates the original affine function. Combining these properties with the affine-minorant representation of finite convex functions~\cite{Rockafellar1970ConvexAnalysis}, we show that every finite objective convex lift is the supremum of its Procrustes minorants; see Theorem~\ref{thm:procrustes_atom_minorant_representation}. Finite maxima of Procrustes atoms consequently approximate arbitrary finite objective convex lifts uniformly on compact subsets; see Corollary~\ref{cor:procrustes_atom_finite_approximation}. Their pullbacks provide compact-uniform approximations of objective polyconvex energies admitting such a finite convex lift. Every finite approximant is exactly objective and polyconvex, without an isotropy assumption.\\
For smooth constitutive computations, we replace the rotation maximum within each atom by a spectral log-trace-exponential of the Davenport matrix and the outer finite maximum by a normalized log-sum-exp function. These smooth approximations retain convexity and exact objectivity, while their errors are controlled independently and uniformly~\cite{Nesterov2005SmoothMinimization,Lewis1996ConvexAnalysis}. Proposition~\ref{prop:smoothProcrustes_approximation} shows that the resulting finite analytic architectures approximate every finite objective convex lift locally uniformly on its domain. Corollary~\ref{cor:smoothProcrustes_controlled_orbit_leakage} additionally provides globally non-negative architectures whose residual energy on the lifted reference orbit can be made arbitrarily small.\\
A central difficulty is that favorable properties of a physical hyperelastic energy need not transfer to a convex lift. This obstruction already occurs for the elementary energy
\begin{equation}\label{eq:intro_example_energy}
	W(\fF) = \|\fF\|^2 - 2 \log \det \fF - 3, \qquad \fF \in \GLp.
\end{equation}
The hyperelastic energy in eq.~\eqref{eq:intro_example_energy} is smooth, objective, isotropic, globally non-negative, and normalized at the reference configuration. Its immediate convex lift
\begin{equation}\label{eq:intro_example_naive_lift}
	G_0(\fF,\fH,J) := \|\fF\|^2 - 2 \log J - 3, \qquad (\fF,\fH,J) \in \mathcal{D},
\end{equation}
is smooth but fails to be globally non-negative, since the identity
\begin{equation}\label{eq:intro_example_naive_lift_negative}
	G_0(\bm{0},\bm{0},1) = -3
\end{equation}
holds. Taking the positive part restores non-negativity but destroys differentiability, whereas Proposition~\ref{prop:procrustes_nondifferentiable_canonical_lift} shows that the canonical maximal lift is likewise not differentiable at the lifted reference state. Thus, even an elementary and mechanically regular energy need not possess a natural convex representation that is simultaneously smooth, globally non-negative, and normalized. This explicit example reflects the broader regularity gap between polyconvex functions and their convex representatives~\cite{Bevan2003NondifferentiableLift,Bevan2006ConvexRepresentatives}.\\
The example changes the appropriate notion of approximation. Ambient gradient convergence cannot be required when the selected target lift is not differentiable. The first Piola--Kirchhoff stress depends instead on the projection of an ambient subgradient through the adjoint of the linearized minor embedding. Lemma~\ref{lem:physicalC1_projected_subgradients} shows that every ambient subgradient induces the same projected stress whenever the physical pullback is differentiable. Local gradient bounds, outer convergence of convex subdifferentials~\cite[Theorem~24.5]{Rockafellar1970ConvexAnalysis}, and this projected uniqueness lead to locally uniform convergence of the physical stresses in Proposition~\ref{prop:physicalC1_projected_gradient_convergence}. Consequently, Theorem~\ref{thm:physicalC1_expressivity} provides finite analytic objective polyconvex energies converging to every admissible target in physical $C^1_{\mathrm{loc}}$, without requiring differentiability of the selected target lift.\\
We further construct vanishing reference branches with an arbitrary prescribed self-adjoint positive-definite stiffness $\mathbb{C}_* : V \rightarrow V$; see Proposition~\ref{prop:normalizedProcrustes_reference_branches}. Seven smoothed atoms realize exactly balanced reference stresses of order $\kappa^2$. Pooling these branches with the scale $\tau_\kappa = \kappa^4$ retains an order-one covariance contribution to the reference Hessian, and a finite-dimensional implicit-function argument corrects the remaining intrinsic stiffness exactly. The resulting objective convex lifts converge locally uniformly to zero, while their physical pullbacks converge to zero in $C^1_{\mathrm{loc}}$ and retain the prescribed stiffness at the reference configuration. Thus, the reference stiffness determines the infinitesimal response but does not identify the finite-strain constitutive law within the approximation class considered here. Conversely, any known self-adjoint positive-definite linear stiffness can be imposed exactly without restricting physical $C^1_{\mathrm{loc}}$ expressivity.\\
Finally, we combine a non-negative bulk approximation, a vanishing reference branch, an objective coercive barrier, and an exact smooth maximum. Proposition~\ref{prop:normalizedProcrustes_assembly} produces finite smooth convex objective lifts whose physical pullbacks are globally non-negative and coercive, vanish exactly on the rotation group, possess a stress-free reference configuration, and realize the prescribed stiffness. The exact selection regions of the smooth maximum protect the complete reference jet, while the bulk branch retains locally uniform approximation of the target lift. Theorem~\ref{thm:normalizedProcrustes_expressivity} consequently shows that every objective globally non-negative polyconvex energy in $C^1(\GLp)$ with zero set $\SO$ admits mechanically normalized approximations converging in physical $C^1_{\mathrm{loc}}$ and carrying an arbitrary self-adjoint positive-definite reference stiffness.


\section{Objective polyconvex representation}
\label{sec:procrustes}

\subsection{Objective convex lifts}
\label{sec:procrustes_setting}

Let
\begin{equation}\label{eq:procrustes_hyperelastic_energy}
	W : \GLp \rightarrow \R
\end{equation}
be a continuously differentiable hyperelastic energy with the first Piola--Kirchhoff stress
\begin{equation}\label{eq:procrustes_first_piola_kirchhoff_stress}
	\fP(\fF) := D_{\fF}W(\fF), \qquad \fF \in \GLp.
\end{equation}
Objectivity, global non-negativity, and normalization at the identity mean
\begin{equation}\label{eq:procrustes_objectivity}
	W(\fQ\fF) = W(\fF), \qquad \fF \in \GLp, \quad \fQ \in \SO,
\end{equation}
\begin{equation}\label{eq:procrustes_nonnegative_energy}
	W(\fF) \geq 0, \qquad \fF \in \GLp,
\end{equation}
and
\begin{equation}\label{eq:procrustes_energy_rest_state}
	W(\fI) = 0.
\end{equation}
The conditions in eqs.~\eqref{eq:procrustes_nonnegative_energy} and \eqref{eq:procrustes_energy_rest_state} imply the stress-free reference condition
\begin{equation}\label{eq:procrustes_stress_free_rest_state}
	\fP(\fI) = \bm{0}.
\end{equation}
A closed subgroup $\symmetrygroup \subseteq \SO$ is a material symmetry group if
\begin{equation}\label{eq:procrustes_material_symmetry}
	W(\fF\fR) = W(\fF), \qquad \fF \in \GLp, \quad \fR \in \symmetrygroup.
\end{equation}
The trivial group describes general anisotropy, whereas $\symmetrygroup = \SO$ corresponds to isotropy.\\
Define the convex minor domain and its ambient space by
\begin{equation}\label{eq:procrustes_minor_domain}
	\mathcal{D} := \R^{3 \times 3} \times \R^{3 \times 3} \times \R_{>0}
\end{equation}
and
\begin{equation}\label{eq:procrustes_minor_space}
	\mathcal{X} := \R^{3 \times 3} \times \R^{3 \times 3} \times \R,
\end{equation}
respectively, and introduce the minor embedding
\begin{equation}\label{eq:procrustes_minor_embedding}
	\fM : \GLp \rightarrow \mathcal{D}, \qquad \fM(\fF) := (\fF,\cof\fF,\det\fF).
\end{equation}
The hyperelastic energy $W$ is polyconvex if it admits a finite convex lift
\begin{equation}\label{eq:procrustes_convex_lift}
	G : \mathcal{D} \rightarrow \R
\end{equation}
satisfying the representation
\begin{equation}\label{eq:procrustes_polyconvex_representation}
	W = G \circ \fM.
\end{equation}
Here and below, a finite convex lift means a convex function which is real-valued on all of $\mathcal{D}$, in contrast to an extended-real-valued convex function. The adjective finite in this sense is unrelated to the finite number of atoms in the architectures introduced below.\\
Ball's convex-hull identity
\begin{equation}\label{eq:procrustes_ball_convex_hull}
	\operatorname{conv}(\fM(\GLp)) = \mathcal{D}
\end{equation}
shows that the domain $\mathcal{D}$ is the natural convex ambient domain for finite convex lifts~\cite{Ball1976Polyconvexity,Ciarlet1988Elasticity}.\\
Convex lifts are not unique. The smooth, objective, and isotropic hyperelastic energy
\begin{equation}\label{eq:procrustes_example_energy}
	W(\fF) := \|\fF\|^2 - 2 \log\det\fF - 3, \qquad \fF \in \GLp,
\end{equation}
is globally non-negative because its singular values satisfy the identity
\begin{equation}\label{eq:procrustes_energy_singular_values}
	W(\fF) = \sum_{i = 1}^3 \bigl(\sigma_i^2 - 2 \, \log\sigma_i - 1\bigr) \geq 0.
\end{equation}
It admits the smooth convex lift
\begin{equation}\label{eq:procrustes_naive_lift}
	G_0(\fF,\fH,J) := \|\fF\|^2 - 2 \log J - 3, \qquad (\fF,\fH,J) \in \mathcal{D},
\end{equation}
which is not globally non-negative, as shown by the identity
\begin{equation}\label{eq:procrustes_naive_lift_negative}
	G_0(\bm{0},\bm{0},1) = -3.
\end{equation}
The positive part
\begin{equation}\label{eq:procrustes_modified_lift}
	G_1 := \max\{0,G_0\}
\end{equation}
is another convex lift because the hyperelastic energy in eq.~\eqref{eq:procrustes_example_energy} is non-negative. The same energy possesses the canonical maximal lift
\begin{equation}\label{eq:procrustes_canonical_maximal_lift}
	G_{\max}(\fX) := \inf\left\{\sum_{i = 1}^{20}\lambda_i \, W(\fF_i) \;\middle|\; \lambda_i \geq 0,\ \sum_{i = 1}^{20}\lambda_i = 1,\ \sum_{i = 1}^{20}\lambda_i \, \fM(\fF_i) = \fX\right\}, \qquad \fX \in \mathcal{D},
\end{equation}
which is the restriction of the Busemann representative studied by Bevan~\cite{Bevan2006ConvexRepresentatives}. The number $20$ follows from Carathéodory's theorem because the ambient minor space $\mathcal{X}$ has dimension $19$.\\
The spatial and material transformations induce the lifted actions
\begin{equation}\label{eq:procrustes_left_action_objectivity}
	\rho_{\fQ}(\fF,\fH,J) := (\fQ\fF,\fQ\fH,J)
\end{equation}
and
\begin{equation}\label{eq:procrustes_right_action_symmetry}
	\gamma_{\fR}(\fF,\fH,J) := (\fF\fR,\fH\fR,J),
\end{equation}
which satisfy the equivariance identity
\begin{equation}\label{eq:procrustes_minor_embedding_equivariance}
	\fM(\fQ\fF\fR) = \rho_{\fQ}\gamma_{\fR}\fM(\fF), \qquad \fF \in \GLp, \quad \fQ \in \SO, \quad \fR \in \symmetrygroup.
\end{equation}
A function $G : \mathcal{D} \rightarrow \R$ is objective if it is invariant under every lifted action $\rho_{\fQ}$. The following proposition records the structure-preserving selection of convex lifts.
\begin{prop}[Structure-preserving convex lifts]\label{prop:procrustes_lift_inheritance_properties}
	Let the polyconvex energy $W : \GLp \rightarrow \R$ admit a finite convex lift on $\mathcal{D}$. If the hyperelastic energy is objective, globally non-negative, or invariant under the material symmetry group $\symmetrygroup$, then a finite convex lift may be selected with the corresponding properties. All three properties may be imposed simultaneously. Moreover, the normalization $W(\fI)=0$ implies the identity
	\begin{equation}\label{eq:procrustes_lift_rest_state_energy}
		G(\fX_{\fI}) = 0, \qquad \fX_{\fI} := \fM(\fI) = (\fI,\fI,1),
	\end{equation}
	for every convex lift $G$.
\end{prop}
The arguments for Proposition~\ref{prop:procrustes_lift_inheritance_properties} are supplied in Appendix~\ref{apx:procrustes_lift_properties}.\\
The regularity of the physical energy need not transfer to a convex lift. Bevan constructed a $C^{1,1}$ polyconvex function without a differentiable convex representative~\cite{Bevan2003NondifferentiableLift}. The following elementary example shows that even the canonical maximal lift of the smooth, objective, and isotropic energy in eq.~\eqref{eq:procrustes_example_energy} may fail to be differentiable.
\begin{prop}[Nondifferentiability of the canonical maximal lift]\label{prop:procrustes_nondifferentiable_canonical_lift}
	The canonical maximal lift $G_{\max}$ of the hyperelastic energy in eq.~\eqref{eq:procrustes_example_energy} is not differentiable at the lifted reference state $\fX_{\fI}$.
\end{prop}
Proposition~\ref{prop:procrustes_nondifferentiable_canonical_lift} concerns the canonical maximal lift of the particular energy in eq.~\eqref{eq:procrustes_example_energy}; it does not exclude other differentiable convex lifts of the same energy, such as the lift in eq.~\eqref{eq:procrustes_naive_lift}. The stronger possibility that a physically smooth polyconvex energy possesses no differentiable convex representative is supplied separately by Bevan's example~\cite{Bevan2003NondifferentiableLift}.\\
The arguments for Proposition~\ref{prop:procrustes_nondifferentiable_canonical_lift} are supplied in Appendix~\ref{apx:procrustes_nondifferentiable_lift}. Consequently, the approximation of the hyperelastic energy and its first Piola--Kirchhoff stress cannot rely on ambient differentiability of the selected convex lift.

\subsection{Procrustes atoms}
\label{sec:procrustes_procrustes_atom}

Every finite convex function on an open convex domain is the supremum of its affine minorants~\cite[Section~12]{Rockafellar1970ConvexAnalysis}. Accordingly, a finite objective convex lift $G : \mathcal{D} \rightarrow \R$ admits the representation
\begin{equation}\label{eq:procrustes_atom_affine_minorant_representation}
	G(\fX) = \sup\left\{\ell_{\fA,\fB,c,d}(\fX) \;\middle|\; (\fA,\fB,c,d) \in \mathcal{P},\ \ell_{\fA,\fB,c,d} \leq G \text{ on } \mathcal{D}\right\}, \qquad \fX \in \mathcal{D},
\end{equation}
with the affine function
\begin{equation}\label{eq:procrustes_atom_affine_minorant}
	\ell_{\fA,\fB,c,d}(\fF,\fH,J) := \fA : \fF + \fB : \fH + c \, J + d
\end{equation}
and the minor space
\begin{equation}\label{eq:procrustes_atom_parameter_space}
	\mathcal{P} := \R^{3 \times 3} \times \R^{3 \times 3} \times \R \times \R.
\end{equation}
Orbit maximization turns every affine function into the Procrustes atom
\begin{equation}\label{eq:procrustes_atom_definition}
	\pi_{\fA,\fB,c,d}(\fX) := \max_{\fQ \in \SO}\ell_{\fA,\fB,c,d}(\rho_{\fQ}\fX), \qquad \fX \in \mathcal{D}.
\end{equation}
The cyclicity of the trace implies the explicit representation
\begin{equation}\label{eq:procrustes_atom_explicit_representation}
	\pi_{\fA,\fB,c,d}(\fF,\fH,J) = h_{\SO}(\fF\fA^T + \fH\fB^T) + c \, J + d,
\end{equation}
with the determinant-constrained Procrustes support 
\begin{equation}\label{eq:procrustes_atom_support_function}
	h_{\SO}(\fZ) := \max_{\fQ \in \SO}\tr(\fQ\fZ), \qquad \fZ \in \R^{3 \times 3}.
\end{equation}
The following proposition collects the properties used below.
\begin{prop}[Properties of Procrustes atoms]\label{prop:procrustes_atom_properties}
	Every Procrustes atom is finite, continuous, convex, and objective. If the singular values of the matrix $\fZ$ satisfy
	\begin{equation}\label{eq:procrustes_atom_ordered_singular_values}
		\sigma_1 \geq \sigma_2 \geq \sigma_3 \geq 0,
	\end{equation}
	then the determinant-constrained Procrustes formula~\cite[Theorem~1]{LawrenceBernalWitzgall2019Kabsch} reads
	\begin{equation}\label{eq:procrustes_atom_support_singular_values}
		h_{\SO}(\fZ) = \begin{cases}\sigma_1 + \sigma_2 + \sigma_3, & \det\fZ \geq 0,\\ \sigma_1 + \sigma_2 - \sigma_3, & \det\fZ < 0.\end{cases}
	\end{equation}
	The Davenport representation~\cite{Davenport1968Rotations} is
	\begin{equation}\label{eq:procrustes_atom_davenport_eigenvalue}
		h_{\SO}(\fZ) = \lambda_{\max}(\fK(\fZ)),
	\end{equation}
	where
	\begin{equation}\label{eq:procrustes_atom_davenport_matrix}
		\fK(\fZ) := \begin{pmatrix}\fZ + \fZ^T - \tr(\fZ)\fI & \fz(\fZ)\\ \fz(\fZ)^T & \tr(\fZ)\end{pmatrix}
	\end{equation}
	and
	\begin{equation}\label{eq:procrustes_atom_davenport_vector}
		\fz(\fZ) := \begin{pmatrix}Z_{23} - Z_{32}\\ Z_{31} - Z_{13}\\ Z_{12} - Z_{21}\end{pmatrix}.
	\end{equation}
	In particular, the support is non-negative:
	\begin{equation}\label{eq:procrustes_atom_support_nonnegative}
		h_{\SO}(\fZ) \geq 0, \qquad \fZ \in \R^{3 \times 3}.
	\end{equation}
\end{prop}
The arguments for Proposition~\ref{prop:procrustes_atom_properties} are supplied in Appendix~\ref{apx:procrustes_atom_properties}. The Procrustes support and the corresponding atoms need not be differentiable, which motivates the spectral smoothing in Section~\ref{sec:smoothProcrustes}.

\subsection{Representation by Procrustes minorants}
\label{sec:procrustes_atom_representation}

A Procrustes atom is a minorant of the objective convex function $G$ if
\begin{equation}\label{eq:procrustes_atom_minorant_condition}
	\pi_{\fA,\fB,c,d} \leq G \quad \text{on } \mathcal{D}.
\end{equation}
Orbit maximization preserves affine minorants of objective convex functions and does not reduce their pointwise approximation power.
\begin{thm}[Procrustes-minorant representation]\label{thm:procrustes_atom_minorant_representation}
	Every finite objective convex function $G : \mathcal{D} \rightarrow \R$ admits the representation
	\begin{equation}\label{eq:procrustes_atom_minorant_representation}
		G(\fX) = \sup\left\{\pi_{\fA,\fB,c,d}(\fX) \;\middle|\; (\fA,\fB,c,d) \in \mathcal{P},\ \pi_{\fA,\fB,c,d} \leq G \text{ on } \mathcal{D}\right\}, \qquad \fX \in \mathcal{D}.
	\end{equation}
\end{thm}
Indeed, objectivity implies that the orbit maximum of an affine minorant remains below $G$, whereas the identity rotation ensures that it dominates the original affine function. The affine-minorant representation in eq.~\eqref{eq:procrustes_atom_affine_minorant_representation} then implies the claim.\\
For parameter tuples $(\fA_i,\fB_i,c_i,d_i) \in \mathcal{P}$, define the finite hard Procrustes architecture
\begin{equation}\label{eq:procrustes_atom_architecture}
	G_{\fTheta} := \max_{i = 1,\ldots,N}\pi_{\fA_i,\fB_i,c_i,d_i}.
\end{equation}
Theorem~\ref{thm:procrustes_atom_minorant_representation} and compactness lead to the finite approximation result.
\begin{cor}[Finite Procrustes approximation]\label{cor:procrustes_atom_finite_approximation}
	For every finite objective convex function $G : \mathcal{D} \rightarrow \R$, every compact set $\mathcal{K} \subseteq \mathcal{D}$, and every $\eps > 0$, there is a finite hard Procrustes architecture satisfying
	\begin{equation}\label{eq:procrustes_atom_uniform_lift_approximation}
		0 \leq G(\fX) - G_{\fTheta}(\fX) < \eps, \qquad \fX \in \mathcal{K}.
	\end{equation}
\end{cor}
The arguments for Corollary~\ref{cor:procrustes_atom_finite_approximation} are supplied in Appendix~\ref{apx:procrustes_atom_universal_approximation}. Applying the corollary on the compact minor image $\fM(K)$ yields the physical approximation
\begin{equation}\label{eq:procrustes_atom_uniform_energy_approximation}
	0 \leq W(\fF) - (G_{\fTheta} \circ \fM)(\fF) < \eps, \qquad \fF \in K.
\end{equation}
The resulting hyperelastic energy is objective and polyconvex. Section~\ref{sec:smoothProcrustes} replaces both maximum operations by smooth convex approximations.


\section{Smooth Procrustes approximation}
\label{sec:smoothProcrustes}

\subsection{Smoothed Procrustes atoms}
\label{sec:smoothProcrustes_atoms}

The Davenport representation in eq.~\eqref{eq:procrustes_atom_davenport_eigenvalue} permits a smooth spectral replacement of the Procrustes support. For a positive integer $N$ and a smoothing parameter $\mu > 0$, define
\begin{equation}\label{eq:smoothProcrustes_normalized_log_sum_exp}
	\operatorname{LSE}_{\mu,N}(x_1,\ldots,x_N) := \mu \log\left(\frac{1}{N}\sum_{i = 1}^N \exp\left(\frac{x_i}{\mu}\right)\right).
\end{equation}
The normalized log-sum-exp function is analytic, convex, coordinatewise nondecreasing, and satisfies the estimate
\begin{equation}\label{eq:smoothProcrustes_log_sum_exp_estimate}
	\max_{i = 1,\ldots,N}x_i-\mu\log N \leq \operatorname{LSE}_{\mu,N}(x_1,\ldots,x_N) \leq \max_{i = 1,\ldots,N}x_i;
\end{equation}
see Nesterov~\cite[Lemma~4]{Nesterov2005SmoothMinimization}.\\
Quaternion multiplication induces, for every rotation $\fQ \in \SO$, an orthogonal matrix $\fU_{\fQ} \in \textrm{O}(4)$ such that
\begin{equation}\label{eq:smoothProcrustes_davenport_invariance}
	\fK(\fQ\fZ) = \fU_{\fQ}^T\fK(\fZ)\fU_{\fQ}, \qquad \fZ \in \R^{3\times3}.
\end{equation}
Moreover, the orthogonal matrix
\begin{equation}\label{eq:smoothProcrustes_davenport_transposition_matrix}
	\fT_4 := \operatorname{diag}(1,1,1,-1)
\end{equation}
satisfies the identity
\begin{equation}\label{eq:smoothProcrustes_davenport_transposition}
	\fK(\fZ^T) = \fT_4^T\fK(\fZ)\fT_4.
\end{equation}
Indeed, the quadratic-form identity in eq.~\eqref{eq:procrustes_atom_appendix_davenport_quadratic_form} transforms by an orthogonal change of quaternion coordinates under multiplication by a rotation, whereas eq.~\eqref{eq:smoothProcrustes_davenport_transposition} follows directly from the block structure of the Davenport matrix.\\
For $\mu > 0$, define the smoothed Procrustes support
\begin{equation}\label{eq:smoothProcrustes_smoothed_support_function}
	h_{\SO,\mu}(\fZ) := \mu \log\left(\frac{1}{4}\tr\exp\left(\frac{\fK(\fZ)}{\mu}\right)\right), \qquad \fZ \in \R^{3\times3}.
\end{equation}
If $\lambda_1(\fZ),\ldots,\lambda_4(\fZ)$ denote the eigenvalues of the Davenport matrix, then
\begin{equation}\label{eq:smoothProcrustes_smoothed_support_spectral_representation}
	h_{\SO,\mu}(\fZ) = \operatorname{LSE}_{\mu,4}\bigl(\lambda_1(\fZ),\ldots,\lambda_4(\fZ)\bigr).
\end{equation}
The following proposition records the properties required for smooth approximation.
\begin{prop}[Smoothed Procrustes support]\label{prop:smoothProcrustes_smoothed_support_properties}
	The smoothed Procrustes support is analytic, convex, non-negative, and bi-invariant:
	\begin{equation}\label{eq:smoothProcrustes_smoothed_support_biinvariance}
		h_{\SO,\mu}(\fQ\fZ\fR) = h_{\SO,\mu}(\fZ), \qquad \fQ, \fR \in \SO, \quad \fZ \in \R^{3\times3}.
	\end{equation}
	It satisfies the uniform estimate
	\begin{equation}\label{eq:smoothProcrustes_smoothed_support_estimate}
		h_{\SO}(\fZ)-\mu\log 4 \leq h_{\SO,\mu}(\fZ) \leq h_{\SO}(\fZ), \qquad \fZ \in \R^{3\times3}.
	\end{equation}
\end{prop}
The analyticity and convexity follow from the corresponding properties of the spectral log-trace-exponential function~\cite[Corollary~2.4]{Lewis1996ConvexAnalysis}. Left invariance and transposition invariance follow from eqs.~\eqref{eq:smoothProcrustes_davenport_invariance} and \eqref{eq:smoothProcrustes_davenport_transposition}. Right invariance follows from these identities through
\begin{equation}\label{eq:smoothProcrustes_right_invariance}
	h_{\SO,\mu}(\fZ\fR) = h_{\SO,\mu}((\fZ\fR)^T) = h_{\SO,\mu}(\fR^T\fZ^T) = h_{\SO,\mu}(\fZ^T) = h_{\SO,\mu}(\fZ), \qquad \fR \in \SO.
\end{equation}
The remaining claims follow from eq.~\eqref{eq:smoothProcrustes_log_sum_exp_estimate}.\\
For the normalized construction in Section~\ref{sec:normalizedProcrustes}, we additionally record the strict zero set and the linear growth estimate
\begin{equation}\label{eq:smoothProcrustes_smoothed_support_zero_set}
	h_{\SO,\mu}(\fZ)=0 \quad\Longleftrightarrow\quad \fZ=\bm{0}
\end{equation}
and
\begin{equation}\label{eq:smoothProcrustes_smoothed_support_linear_growth}
	h_{\SO,\mu}(\fZ) \geq \frac{1}{\sqrt{3}}\|\fZ\|-\mu\log 4.
\end{equation}
At the zero matrix, the smoothed support satisfies the complete second-order identity
\begin{equation}\label{eq:smoothProcrustes_smoothed_support_value_at_zero}
	h_{\SO,\mu}(\bm{0})=0,
\end{equation}
\begin{equation}\label{eq:smoothProcrustes_smoothed_support_gradient_at_zero}
	Dh_{\SO,\mu}(\bm{0})=\bm{0},
\end{equation}
and
\begin{equation}\label{eq:smoothProcrustes_smoothed_support_hessian_at_zero}
	D^2h_{\SO,\mu}(\bm{0})[\fZ_1,\fZ_2] = \frac{1}{\mu}\fZ_1:\fZ_2.
\end{equation}
The arguments for eqs.~\eqref{eq:smoothProcrustes_smoothed_support_zero_set}--\eqref{eq:smoothProcrustes_smoothed_support_hessian_at_zero} are supplied in Appendix~\ref{apx:smoothProcrustes_smoothed_support_properties}.\\
Replacing the support in eq.~\eqref{eq:procrustes_atom_explicit_representation} leads to the smoothed Procrustes atom
\begin{equation}\label{eq:smoothProcrustes_smoothed_atom}
	\psi_{\mu,\fA,\fB,c,d}(\fF,\fH,J) := h_{\SO,\mu}(\fF\fA^T+\fH\fB^T)+c \, J+d.
\end{equation}
Affine composition and Proposition~\ref{prop:smoothProcrustes_smoothed_support_properties} imply that every smoothed atom is analytic, convex, and objective and satisfies the uniform estimate
\begin{equation}\label{eq:smoothProcrustes_smoothed_atom_estimate}
	\pi_{\fA,\fB,c,d}(\fX)-\mu\log 4 \leq \psi_{\mu,\fA,\fB,c,d}(\fX) \leq \pi_{\fA,\fB,c,d}(\fX), \qquad \fX \in \mathcal{D}.
\end{equation}

\subsection{Smooth finite architectures}
\label{sec:smoothProcrustes_architectures}

For an outer smoothing parameter $\tau > 0$ and smoothed atoms $\psi_i:=\psi_{\mu_i,\fA_i,\fB_i,c_i,d_i}$, define
\begin{equation}\label{eq:smoothProcrustes_architecture}
	G_{\fTheta}(\fX) := \operatorname{LSE}_{\tau,N}\bigl(\psi_1(\fX),\ldots,\psi_N(\fX)\bigr).
\end{equation}
The architecture is analytic, convex, and objective. Its associated hard architecture
\begin{equation}\label{eq:smoothProcrustes_associated_hard_architecture}
	H_{\fTheta}(\fX) := \max_{i = 1,\ldots,N}\pi_{\fA_i,\fB_i,c_i,d_i}(\fX)
\end{equation}
satisfies the estimate
\begin{equation}\label{eq:smoothProcrustes_architecture_estimate}
	H_{\fTheta}(\fX)-\max_{i = 1,\ldots,N}\mu_i\log 4-\tau\log N \leq G_{\fTheta}(\fX) \leq H_{\fTheta}(\fX).
\end{equation}
Thus, the inner and outer smoothing errors are controlled independently and uniformly on $\mathcal{D}$.
\begin{prop}[Smooth Procrustes approximation]\label{prop:smoothProcrustes_approximation}
	Let $G : \mathcal{D}\rightarrow\R$ be finite, convex, and objective. For every compact set $\mathcal{K} \subseteq \mathcal{D}$ and every $\eps > 0$, there is a finite smooth Procrustes architecture such that
	\begin{equation}\label{eq:smoothProcrustes_approximation}
		\sup_{\fX \in \mathcal{K}}|G_{\fTheta}(\fX)-G(\fX)|<\eps.
	\end{equation}
	In particular, there is a sequence of finite smooth Procrustes architectures satisfying
	\begin{equation}\label{eq:smoothProcrustes_local_convergence}
		G_n\longrightarrow G \qquad\text{locally uniformly on }\mathcal{D}.
	\end{equation}
\end{prop}
Indeed, Corollary~\ref{cor:procrustes_atom_finite_approximation} provides a finite hard architecture with error below $\eps/2$, and eq.~\eqref{eq:smoothProcrustes_architecture_estimate} permits the smoothing parameters to be selected with total error below $\eps/2$. A compact exhaustion leads to the sequential statement.\\
To retain global non-negativity, we add the zero function as an outer branch. The resulting architecture is
\begin{equation}\label{eq:smoothProcrustes_nonnegative_architecture}
	\widehat G_{\fTheta}(\fX) := \tau\log\left(1+\sum_{i = 1}^N\exp\left(\frac{\psi_i(\fX)}{\tau}\right)\right).
\end{equation}
Unlike the normalized log-sum-exp function in eq.~\eqref{eq:smoothProcrustes_normalized_log_sum_exp}, the expression in eq.~\eqref{eq:smoothProcrustes_nonnegative_architecture} is not divided by the number of branches. It therefore approximates the positive-part maximum from above, whereas the normalized function in eq.~\eqref{eq:smoothProcrustes_normalized_log_sum_exp} approximates the finite maximum from below.
It is analytic, convex, objective, globally non-negative, and satisfies the estimate
\begin{equation}\label{eq:smoothProcrustes_nonnegative_architecture_estimate}
	\max\left\{0,\max_i \psi_i(\fX)\right\} \leq \widehat G_{\fTheta}(\fX) \leq \max\left\{0,\max_i \psi_i(\fX)\right\} + \tau \log(N + 1).
\end{equation}
For the later mechanical normalization, the approximating architecture must have arbitrarily small residual energy on all lifted rotations, not only at the lifted reference state. Define the lifted rotation orbit by
\begin{equation}\label{eq:smoothProcrustes_lifted_rotation_orbit}
	\mathcal{O}_{\fI} := \fM(\SO) = \{(\fQ,\fQ,1) \mid \fQ \in \SO\}.
\end{equation}
The following corollary obtains this additional control by applying the compact-uniform approximation to the union of the prescribed compact set and the lifted rotation orbit.
\begin{cor}[Non-negative approximation with controlled orbit leakage]\label{cor:smoothProcrustes_controlled_orbit_leakage}
	Let $G_0 : \mathcal{D} \rightarrow \R$ be finite, convex, objective, and globally non-negative, and suppose that
	\begin{equation}\label{eq:smoothProcrustes_controlled_orbit_leakage_target}
		G_0(\fX) = 0, \qquad \fX \in \mathcal{O}_{\fI}.
	\end{equation}
	For every compact set $\mathcal{K} \subseteq \mathcal{D}$ and every $\eps,\alpha > 0$, there is an architecture of the form in eq.~\eqref{eq:smoothProcrustes_nonnegative_architecture} satisfying
	\begin{equation}\label{eq:smoothProcrustes_controlled_orbit_leakage_nonnegative}
		\widehat G_{\fTheta}(\fX) \geq 0, \qquad \fX \in \mathcal{D},
	\end{equation}
	\begin{equation}\label{eq:smoothProcrustes_controlled_orbit_leakage_approximation}
		\sup_{\fX \in \mathcal{K}}|\widehat G_{\fTheta}(\fX) - G_0(\fX)| < \eps,
	\end{equation}
	and
	\begin{equation}\label{eq:smoothProcrustes_controlled_orbit_leakage_bound}
		\sup_{\fX \in \mathcal{O}_{\fI}}\widehat G_{\fTheta}(\fX) < \alpha.
	\end{equation}
\end{cor}
The arguments for Corollary~\ref{cor:smoothProcrustes_controlled_orbit_leakage} are supplied in Appendix~\ref{apx:smoothProcrustes_controlled_orbit_leakage}. Section~\ref{sec:physicalC1} turns the locally uniform lift approximation into physical energy and stress approximation.


\section{Physical stress convergence}
\label{sec:physicalC1}

\subsection{Projected convergence of convex gradients}
\label{sec:physicalC1_projected_convergence}

Locally uniform approximation of a convex lift does not imply convergence of its ambient gradients when the limiting lift is not differentiable. The physical stress only depends on the projection under the adjoint of the linearized minor embedding. The following lemma shows that this projection remains uniquely determined.
\begin{lem}[Projected subgradients]\label{lem:physicalC1_projected_subgradients}
	Let $G : \mathcal{D} \rightarrow \R$ be finite and convex, let $\fF \in \GLp$, and suppose that the physical pullback
	\begin{equation}\label{eq:physicalC1_projected_subgradients_pullback}
		W := G \circ \fM
	\end{equation}
	is differentiable at the deformation gradient $\fF$. Then
	\begin{equation}\label{eq:physicalC1_projected_subgradients_set}
		D\fM(\fF)^*\partial G(\fM(\fF)) = \{D_{\fF}W(\fF)\}.
	\end{equation}
	In particular, every ambient subgradient $\fp \in \partial G(\fM(\fF))$ satisfies the identity
	\begin{equation}\label{eq:physicalC1_projected_subgradients_identity}
		D\fM(\fF)^*\fp = D_{\fF}W(\fF).
	\end{equation}
\end{lem}
The arguments for Lemma~\ref{lem:physicalC1_projected_subgradients} are supplied in Appendix~\ref{apx:physicalC1_projected_subgradients}. Thus, any ambiguity of the ambient subgradient lies in the kernel of $D\fM(\fF)^*$ and is mechanically invisible.\\
The outer convergence of subdifferentials under pointwise convergence of finite convex functions~\cite[Theorem~24.5]{Rockafellar1970ConvexAnalysis}, combined with Lemma~\ref{lem:physicalC1_projected_subgradients}, yields the projected convergence required below.
\begin{prop}[Projected convergence of convex gradients]\label{prop:physicalC1_projected_gradient_convergence}
	Let $G_n : \mathcal{D} \rightarrow \R$ be finite, differentiable, and convex, and let $G : \mathcal{D} \rightarrow \R$ be finite and convex. Suppose that
	\begin{equation}\label{eq:physicalC1_lift_convergence}
		G_n \longrightarrow G \qquad \text{locally uniformly on } \mathcal{D}
	\end{equation}
	and
	\begin{equation}\label{eq:physicalC1_pullback_regular}
		G \circ \fM \in C^1(\GLp).
	\end{equation}
	Then
	\begin{equation}\label{eq:physicalC1_projected_gradient_convergence}
		D\fM(\fF)^*DG_n(\fM(\fF)) \longrightarrow D_{\fF}(G \circ \fM)(\fF)
	\end{equation}
	locally uniformly with respect to $\fF \in \GLp$.
\end{prop}
The arguments for Proposition~\ref{prop:physicalC1_projected_gradient_convergence} are supplied in Appendix~\ref{apx:physicalC1_projected_gradient_convergence}. The ambient gradients themselves need not converge when the limiting subdifferential is not a singleton.

\subsection{Procrustes approximation of energy and stress}
\label{sec:physicalC1_procrustes_approximation}

Proposition~\ref{prop:smoothProcrustes_approximation} and Proposition~\ref{prop:physicalC1_projected_gradient_convergence} combine directly at the level of the physical energy.
\begin{thm}[Physical $C^1$ expressivity]\label{thm:physicalC1_expressivity}
	Let $W \in C^1(\GLp)$ be an objective polyconvex energy admitting a finite convex lift on $\mathcal{D}$. Then there is a sequence of finite smooth Procrustes architectures $G_n$ such that the hyperelastic energies
	\begin{equation}\label{eq:physicalC1_approximating_energies}
		W_n := G_n \circ \fM
	\end{equation}
	are analytic, objective, and polyconvex and satisfy
	\begin{equation}\label{eq:physicalC1_energy_stress_convergence}
		W_n \longrightarrow W \qquad \text{in } C^1_{\mathrm{loc}}(\GLp).
	\end{equation}
	Equivalently, for every compact set $K \subseteq \GLp$,
	\begin{equation}\label{eq:physicalC1_compact_energy_stress_convergence}
		\sup_{\fF \in K}|W_n(\fF) - W(\fF)| + \sup_{\fF \in K}\|D_{\fF}W_n(\fF) - D_{\fF}W(\fF)\| \longrightarrow 0.
	\end{equation}
\end{thm}
To establish the theorem, Proposition~\ref{prop:procrustes_lift_inheritance_properties} provides a finite objective convex lift $G$ with $W = G \circ \fM$, and Proposition~\ref{prop:smoothProcrustes_approximation} provides smooth Procrustes architectures satisfying $G_n \rightarrow G$ locally uniformly. Composition with the minor embedding leads to locally uniform convergence of the physical energies. Moreover, the chain rule yields the identity
\begin{equation}\label{eq:physicalC1_approximating_stress}
	D_{\fF}W_n(\fF) = D\fM(\fF)^*DG_n(\fM(\fF)), \qquad \fF \in \GLp.
\end{equation}
Proposition~\ref{prop:physicalC1_projected_gradient_convergence} therefore implies locally uniform convergence of the first Piola--Kirchhoff stresses, as claimed.\\
Theorem~\ref{thm:physicalC1_expressivity} does not require ambient differentiability of the selected convex lift. Section~\ref{sec:normalizedProcrustes} combines non-negative approximation, vanishing reference branches, and a coercive barrier to enforce exact mechanical normalization and a prescribed reference stiffness.

\section{Mechanically normalized approximation}
\label{sec:normalizedProcrustes}

\subsection{Vanishing reference branches with prescribed stiffness}
\label{sec:normalizedProcrustes_reference}

Physical $C^1_{\mathrm{loc}}$ convergence does not control the material tangent. This permits the infinitesimal response to be prescribed independently of the finite-strain approximation. Let
\begin{equation}\label{eq:normalizedProcrustes_symmetric_space}
	V := \operatorname{Sym}(\R^3)
\end{equation}
and define the space of self-adjoint operators on $V$ by
\begin{equation}\label{eq:normalizedProcrustes_self_adjoint_operator_space}
	\mathcal{L}_{\mathrm{sa}}(V) := \left\{\mathbb{A} \in \mathcal{L}(V) \;\middle|\; \mathbb{A}^* = \mathbb{A}\right\}.
\end{equation}
Let $\mathbb{C}_* : V \rightarrow V$ be self-adjoint and positive definite. The restriction to $V$ represents the linear elastic response about the natural reference configuration. Infinitesimal rotational increments belong to the null directions imposed by objectivity, whereas the restriction of the physical Hessian to $V \times V$ corresponds to the conventional fourth-order linear elasticity tensor. Self-adjointness represents the major symmetry, and positive definiteness expresses positive elastic energy for every nonzero infinitesimal strain. No material symmetry beyond these requirements is imposed on $\mathbb{C}_*$. We construct finite analytic objective convex lifts $G_\kappa^{\mathrm{ref}}$ whose physical pullbacks retain the reference jet
\begin{equation}\label{eq:normalizedProcrustes_reference_jet}
	W_\kappa^{\mathrm{ref}}(\fI) = 0, \qquad D_{\fF}W_\kappa^{\mathrm{ref}}(\fI) = \bm{0}, \qquad D_{\fF}^2W_\kappa^{\mathrm{ref}}(\fI)|_{V\times V} = \mathbb{C}_*,
\end{equation}
although the lifts converge locally uniformly to zero. By objectivity and the stress-free reference condition, the complete reference Hessian is determined by this restriction through the identity
\begin{equation}\label{eq:normalizedProcrustes_complete_reference_hessian}
	D_{\fF}^2W_\kappa^{\mathrm{ref}}(\fI)[\fH,\fK] = \operatorname{sym}\fH : \mathbb{C}_* : \operatorname{sym}\fK, \qquad \fH,\fK \in \R^{3 \times 3}.
\end{equation}\\
Fix $\mu > 0$ and consider the special smoothed atom
\begin{equation}\label{eq:normalizedProcrustes_reference_atom}
	G_{\fA,c,d}^{\mathrm{atom}}(\fF,\fH,J) := h_{\SO,\mu}(\fF\fA^T) + c \, J + d.
\end{equation}
Its physical reference stress and intrinsic stiffness are denoted by
\begin{equation}\label{eq:normalizedProcrustes_reference_atom_stress}
	\fP^{\mathrm{atom}}(\fA,c) := D_{\fF}(G_{\fA,c,d}^{\mathrm{atom}} \circ \fM)(\fI)
\end{equation}
and
\begin{equation}\label{eq:normalizedProcrustes_reference_atom_stiffness}
	\bm\varepsilon : \mathbb{C}^{\mathrm{atom}}(\fA,c) : \bm\eta := D_{\fF}^2(G_{\fA,c,d}^{\mathrm{atom}} \circ \fM)(\fI)[\bm\varepsilon,\bm\eta].
\end{equation}
For every compact set $\mathcal{S} \subseteq V$, the implicit-function argument in Appendix~\ref{apx:normalizedProcrustes_reference_branches} provides parameter mappings satisfying
\begin{equation}\label{eq:normalizedProcrustes_small_stress_identity}
	\fP^{\mathrm{atom}}(\fA_{\kappa,\fS},c_{\kappa,\fS}) = \kappa^2 \, \fS, \qquad \fS \in \mathcal{S},
\end{equation}
and the uniform estimates
\begin{equation}\label{eq:normalizedProcrustes_small_stress_estimates}
	\|\fA_{\kappa,\fS}\| = O(\kappa), \qquad |c_{\kappa,\fS}| = O(\kappa^2), \qquad \|\mathbb{C}^{\mathrm{atom}}(\fA_{\kappa,\fS},c_{\kappa,\fS})\| = O(\kappa^2).
\end{equation}
The realization is exact rather than asymptotic. This property is required for the exact cancellation of the pooled reference stress.\\
Select the vertices $\bm\xi_1,\ldots,\bm\xi_7 \in V$ of a regular simplex, normalized by
\begin{equation}\label{eq:normalizedProcrustes_simplex_identities}
	\frac{1}{7}\sum_{i = 1}^7\bm\xi_i = \bm{0}, \qquad \frac{1}{7}\sum_{i = 1}^7\bm\xi_i\otimes \bm\xi_i = \mathbb{I}_V.
\end{equation}
Here, the dyadic product acts according to $(\fA \otimes \fB)[\fX] := (\fB : \fX)\fA$ for $\fA,\fB,\fX \in V$.
For a positive-definite self-adjoint operator $\mathbb{D} : V \rightarrow V$, define
\begin{equation}\label{eq:normalizedProcrustes_stress_directions}
	\fS_i(\mathbb{D}) := \mathbb{D}^{1/2}\bm\xi_i, \qquad i = 1,\ldots,7.
\end{equation}
The simplex identities imply
\begin{equation}\label{eq:normalizedProcrustes_stress_direction_identities}
	\frac{1}{7}\sum_{i = 1}^7\fS_i(\mathbb{D}) = \bm{0}, \qquad \frac{1}{7}\sum_{i = 1}^7\fS_i(\mathbb{D})\otimes\fS_i(\mathbb{D}) = \mathbb{D}.
\end{equation}
Apply the small-stress construction to these seven directions and normalize the corresponding atoms to vanish at $\fX_{\fI}$.
The construction follows a singular covariance-scaling principle. Branch stresses of order $\kappa^2$ vanish in the physical $C^1_{\mathrm{loc}}$ limit, whereas pooling with the temperature $\tau_\kappa = \kappa^4$ rescales their covariance by $\kappa^{-4}$. The resulting covariance contribution to the reference Hessian remains of order one. The intrinsic branch Hessians remain of order $\kappa^2$ and can therefore be corrected by a finite-dimensional implicit-function argument.\\
Thus, the pooling
\begin{equation}\label{eq:normalizedProcrustes_reference_pooling_parameter}
	\tau_\kappa := \kappa^4
\end{equation}
leads to the parametric reference lift
\begin{equation}\label{eq:normalizedProcrustes_parametric_reference_lift}
	G_{\kappa,\mathbb{D}}^{\mathrm{ref}} := \operatorname{LSE}_{\tau_\kappa,7}\bigl(G_{1,\kappa,\mathbb{D}}^{\mathrm{atom}},\ldots,G_{7,\kappa,\mathbb{D}}^{\mathrm{atom}}\bigr).
\end{equation}
Equal branch values at the reference state and the first identity in eq.~\eqref{eq:normalizedProcrustes_stress_direction_identities} imply zero reference stress. The covariance term in the pooled Hessian is
\begin{equation}\label{eq:normalizedProcrustes_reference_covariance}
	\frac{1}{7\tau_\kappa}\sum_{i = 1}^7\kappa^2 \, \fS_i(\mathbb{D})\otimes\kappa^2 \, \fS_i(\mathbb{D}) = \mathbb{D}.
\end{equation}
Thus, branch stresses of order $\kappa^2$ and pooling with $\tau_\kappa = \kappa^4$ retain an order-one stiffness while the constituent branches vanish. The complete stiffness has the form
\begin{equation}\label{eq:normalizedProcrustes_reference_stiffness_decomposition}
	D_{\fF}^2(G_{\kappa,\mathbb{D}}^{\mathrm{ref}} \circ \fM)(\fI)|_{V\times V} = \mathbb{D} + \mathbb{C}^{\mathrm{int}}(\kappa,\mathbb{D}),
\end{equation}
where
\begin{equation}\label{eq:normalizedProcrustes_intrinsic_stiffness_scaling}
	\mathbb{C}^{\mathrm{int}}(\kappa,\mathbb{D}) = \kappa^2\widehat{\mathbb{C}}^{\mathrm{int}}(\kappa,\mathbb{D})
\end{equation}
with a continuously differentiable operator-valued function. A second implicit-function argument therefore provides positive-definite operators $\mathbb{D}_\kappa$ satisfying
\begin{equation}\label{eq:normalizedProcrustes_covariance_curve_properties}
	\mathbb{D}_0 = \mathbb{C}_*, \qquad \mathbb{D}_\kappa + \mathbb{C}^{\mathrm{int}}(\kappa,\mathbb{D}_\kappa) = \mathbb{C}_*.
\end{equation}
Define
\begin{equation}\label{eq:normalizedProcrustes_reference_lift_definition}
	G_\kappa^{\mathrm{ref}} := G_{\kappa,\mathbb{D}_\kappa}^{\mathrm{ref}}, \qquad W_\kappa^{\mathrm{ref}} := G_\kappa^{\mathrm{ref}} \circ \fM.
\end{equation}
\begin{prop}[Vanishing reference branches with prescribed stiffness]\label{prop:normalizedProcrustes_reference_branches}
	For every self-adjoint positive-definite operator $\mathbb{C}_* : V \rightarrow V$, there are $\kappa_0 > 0$ and a family of finite analytic, convex, and objective lifts $G_\kappa^{\mathrm{ref}}$, with $0 < \kappa < \kappa_0$, satisfying
	\begin{equation}\label{eq:normalizedProcrustes_reference_branches_jet}
		W_\kappa^{\mathrm{ref}}(\fI) = 0, \qquad D_{\fF}W_\kappa^{\mathrm{ref}}(\fI) = \bm{0}, \qquad D_{\fF}^2W_\kappa^{\mathrm{ref}}(\fI)|_{V\times V} = \mathbb{C}_*,
	\end{equation}
	and
	\begin{equation}\label{eq:normalizedProcrustes_reference_branches_convergence}
		G_\kappa^{\mathrm{ref}} \longrightarrow 0 \qquad\text{locally uniformly on }\mathcal{D}.
	\end{equation}
	Every physical pullback vanishes on $\SO$. For every sufficiently small $\kappa > 0$, there is an objective neighborhood $\mathcal{U}_\kappa$ of $\SO$ such that
	\begin{equation}\label{eq:normalizedProcrustes_reference_branches_local_positivity}
		W_\kappa^{\mathrm{ref}}(\fF)>0, \qquad \fF \in \mathcal{U}_\kappa \setminus \SO.
	\end{equation}
\end{prop}
The arguments for Proposition~\ref{prop:normalizedProcrustes_reference_branches} are supplied in Appendix~\ref{apx:normalizedProcrustes_reference_branches}. Proposition~\ref{prop:physicalC1_projected_gradient_convergence} additionally implies
\begin{equation}\label{eq:normalizedProcrustes_reference_branches_physical_convergence}
	W_\kappa^{\mathrm{ref}} \longrightarrow 0 \qquad\text{in }C^1_{\mathrm{loc}}(\GLp).
\end{equation}
Indeed, Proposition~\ref{prop:physicalC1_projected_gradient_convergence} applies to every sequence $\kappa_n \downarrow 0$. The sequential characterization of convergence in $C^1_{\mathrm{loc}}(\GLp)$ therefore yields the asserted family convergence.
Thus, the reference stiffness determines the infinitesimal response but does not identify the finite-strain constitutive law. Conversely, it may be imposed exactly without restricting physical $C^1_{\mathrm{loc}}$ expressivity.

\subsection{Global assembly}
\label{sec:normalizedProcrustes_assembly}

Fix $\bar{\mu}>0$ and define the convex barrier
\begin{equation}\label{eq:normalizedProcrustes_barrier}
	G^{\mathrm{bar}}(\fF,\fH,J) := h_{\SO,\bar{\mu}}(\fF - \fH)+J + J^{-1} - 2.
\end{equation}
Its physical pullback is
\begin{equation}\label{eq:normalizedProcrustes_barrier_pullback}
	W^{\mathrm{bar}} := G^{\mathrm{bar}} \circ \fM.
\end{equation}
Here, a physical energy is called constitutively coercive on $\GLp$ if each of its sublevel sets is a compact subset of $\GLp$. No quantitative Sobolev-growth estimate is asserted.
\begin{lem}[Coercive barrier]\label{lem:normalizedProcrustes_barrier}
	The convex lift $G^{\mathrm{bar}}$ is analytic, objective, isotropic, and globally non-negative. The hyperelastic energy $W^{\mathrm{bar}}$ is analytic, objective, isotropic, polyconvex, and constitutively coercive and satisfies
	\begin{equation}\label{eq:normalizedProcrustes_barrier_zero_set}
		(W^{\mathrm{bar}})^{-1}(0) = \SO.
	\end{equation}
\end{lem}
The arguments for Lemma~\ref{lem:normalizedProcrustes_barrier} are supplied in Appendix~\ref{apx:normalizedProcrustes_barrier}.\\
For $\delta > 0$, select a smooth even convex function $\varphi_\delta$ which agrees with the absolute value outside $(-\delta,\delta)$ and define the exact smooth maximum
\begin{equation}\label{eq:normalizedProcrustes_exact_maximum_representation}
	\operatorname{smax}_\delta(a,b) := \frac{1}{2}\bigl(a + b + \varphi_\delta(a - b)\bigr).
\end{equation}
It is smooth, convex, symmetric, coordinatewise nondecreasing, and satisfies
\begin{equation}\label{eq:normalizedProcrustes_exact_maximum_bounds}
	\max\{a,b\} \leq \operatorname{smax}_\delta(a,b) \leq \max\{a,b\}+\frac{\delta}{2}.
\end{equation}
Moreover,
\begin{equation}\label{eq:normalizedProcrustes_exact_maximum_selection}
	a \geq b+\delta \Longrightarrow \operatorname{smax}_\delta(a,b) = a, \qquad b \geq a+\delta \Longrightarrow \operatorname{smax}_\delta(a,b) = b.
\end{equation}
A standard mollification of the absolute value has these properties. The exact selection regions protect the complete reference jet.\\
Let $G_0 : \mathcal{D} \rightarrow \R$ be finite, convex, objective, globally non-negative, and vanish on the lifted rotation orbit. The final assembled lift has the form
\begin{equation}\label{eq:normalizedProcrustes_final_architecture}
	G_n := \operatorname{smax}_{\delta_n}\bigl(G_{\kappa_n}^{\mathrm{ref}},G_n^{\mathrm{bulk}} + \gamma_n \, G^{\mathrm{bar}} - \eta_n\bigr).
\end{equation}
\begin{prop}[Global assembly]\label{prop:normalizedProcrustes_assembly}
	Let $G_0 : \mathcal{D} \rightarrow \R$ be finite, convex, objective, globally non-negative, and vanish on the lifted rotation orbit. Let $\mathbb{C}_* : V \rightarrow V$ be self-adjoint and positive definite. There are analytic, convex, objective, and globally non-negative bulk lifts $G_n^{\mathrm{bulk}}$ and positive sequences $\kappa_n$, $\gamma_n$, $\eta_n$, and $\delta_n$ converging to zero such that the finite $C^\infty$-smooth convex objective lifts in eq.~\eqref{eq:normalizedProcrustes_final_architecture} satisfy
	\begin{equation}\label{eq:normalizedProcrustes_assembly_lift_convergence}
		G_n \longrightarrow G_0 \qquad\text{locally uniformly on }\mathcal{D}.
	\end{equation}
	Their physical pullbacks $W_n := G_n \circ \fM$ are globally non-negative and constitutively coercive and satisfy
	\begin{equation}\label{eq:normalizedProcrustes_assembly_normalization}
		W_n^{-1}(0) = \SO, \qquad D_{\fF}W_n(\fI) = \bm{0},
	\end{equation}
	and
	\begin{equation}\label{eq:normalizedProcrustes_assembly_stiffness}
		D_{\fF}^2W_n(\fI)|_{V\times V} = \mathbb{C}_*.
	\end{equation}
\end{prop}
The constitutive coercivity statement is approximantwise: every fixed physical energy $W_n$ is constitutively coercive, but no coercivity modulus uniform with respect to $n$ is asserted. In particular, the result does not by itself imply convergence of minimizers or equilibrium solutions.\\
The arguments for Proposition~\ref{prop:normalizedProcrustes_assembly} are supplied in Appendix~\ref{apx:normalizedProcrustes_assembly}.

\subsection{Mechanically normalized physical $C^1$ expressivity}
\label{sec:normalizedProcrustes_expressivity}

The normalization result concerns a single natural reference orbit, as expressed by the zero-set condition $W^{-1}(0) = \SO$. Multiwell energies with additional stress-free variants are not covered by the following theorem.
\begin{thm}[Mechanically normalized physical $C^1$ expressivity]\label{thm:normalizedProcrustes_expressivity}
	Let $W \in C^1(\GLp)$ be objective, polyconvex, globally non-negative, and satisfy
	\begin{equation}\label{eq:normalizedProcrustes_expressivity_normalization}
		W^{-1}(0) = \SO.
	\end{equation}
	For every self-adjoint positive-definite stiffness $\mathbb{C}_* : V \rightarrow V$, there is a sequence of finite smooth convex objective lifts $G_n$ whose physical pullbacks $W_n := G_n \circ \fM$ are globally non-negative and constitutively coercive and satisfy
	\begin{equation}\label{eq:normalizedProcrustes_expressivity_exact_normalization}
		W_n^{-1}(0) = \SO, \qquad D_{\fF}W_n(\fI) = \bm{0},
	\end{equation}
	\begin{equation}\label{eq:normalizedProcrustes_expressivity_prescribed_stiffness}
		D_{\fF}^2W_n(\fI)|_{V\times V} = \mathbb{C}_*,
	\end{equation}
	and
	\begin{equation}\label{eq:normalizedProcrustes_expressivity_physical_convergence}
		W_n \longrightarrow W \qquad\text{in }C^1_{\mathrm{loc}}(\GLp).
	\end{equation}
\end{thm}
The constitutive coercivity is approximantwise and no uniform coercivity modulus is asserted. The theorem does not by itself imply convergence of minimizers or equilibrium solutions.
Proposition~\ref{prop:procrustes_lift_inheritance_properties} provides a finite convex objective globally non-negative lift $G_0$ of the target energy. The zero-set condition in eq.~\eqref{eq:normalizedProcrustes_expressivity_normalization} implies $W(\fI)=0$, and the lift representation and objectivity yield the identity
\begin{equation}\label{eq:normalizedProcrustes_target_lift_rotation_orbit}
	G_0(\fM(\fQ)) = G_0(\rho_{\fQ}\fX_{\fI}) = G_0(\fX_{\fI}) = W(\fI) = 0, \qquad \fQ \in \SO.
\end{equation}
Thus, the convex lift $G_0$ satisfies every assumption of Proposition~\ref{prop:normalizedProcrustes_assembly}, which provides the assembled lifts with exact normalization and prescribed stiffness. Their locally uniform convergence to $G_0$, together with the regularity $G_0 \circ \fM = W \in C^1(\GLp)$, permits the application of Proposition~\ref{prop:physicalC1_projected_gradient_convergence}. The resulting physical energy and stress convergence is precisely the convergence in eq.~\eqref{eq:normalizedProcrustes_expressivity_physical_convergence}, as claimed.


\section{Conclusions and outlook}
\label{sec:conclusions}

The results of this work separate two roles that are easily conflated in polyconvex constitutive modeling. The convex lift is an auxiliary representation on the ambient minor space, selected to enforce polyconvexity and objectivity through a finite architecture. The material law, by contrast, is the physical pullback of this representation and is observed through its energy and constitutive derivatives on realizable deformation states. Orbit maximization turns affine minorants into objective Procrustes minorants, and these minorants represent arbitrary finite objective convex lifts. The spectral and log-sum-exp smoothing is analytic, whereas the final mechanically normalized assembly is $C^\infty$-smooth because it uses an exact smooth maximum. The resulting architecture therefore realizes polyconvexity in the ambient space without treating a particular convex lift as an independently identifiable material quantity.\\
This distinction changes the appropriate notion of constitutive expressivity. A smooth physical polyconvex energy need not possess a differentiable convex representative, and the elementary example in eq.~\eqref{eq:intro_example_energy} shows that even natural lift selections may fail to combine smoothness, global non-negativity, and normalization. Ambient gradient approximation is consequently neither intrinsic nor generally available. The physical stress remains well defined because every ambient subgradient projects to the same first Piola--Kirchhoff stress whenever the physical pullback is differentiable. Thus, locally uniform approximation of convex lifts controls the physical energy and stress even when the ambient gradients themselves do not converge. In this precise sense, convexity provides constitutive derivative stability along the physical minor manifold. This statement concerns the analytical coupling of energy and stress within a convergent model sequence; it does not replace statistical generalization, sampling, or validation analyses for learned constitutive models.\\
The prescribed-stiffness construction exposes a second separation. An arbitrary self-adjoint positive-definite reference stiffness $\mathbb{C}_* : V \rightarrow V$ can be carried by smooth objective convex reference branches whose lifts converge locally uniformly to zero and whose physical pullbacks converge to zero in $C^1_{\mathrm{loc}}(\GLp)$. The infinitesimal response can therefore remain fixed while the corresponding finite-strain contribution disappears at the level of energy and stress. Reference stiffness consequently determines the local quadratic response but does not identify the finite-strain constitutive law within the class considered here. Linear calibration and finite-strain constitutive identification are mathematically distinct tasks. Conversely, reliable linear-elastic information may be imposed exactly as an architectural constraint without reducing the physical $C^1_{\mathrm{loc}}$ expressivity available for the nonlinear response.\\
This separation is compatible with the simultaneous exact enforcement of the mechanical normalization conditions considered here. The assembled approximants are objective and polyconvex; their physical pullbacks are globally non-negative and constitutively coercive, vanish exactly on $\SO$, possess a stress-free reference configuration, and realize an arbitrarily prescribed self-adjoint positive-definite stiffness. These properties hold for every finite approximant rather than only in the limit. At the same time, the physical energies and first Piola--Kirchhoff stresses converge locally uniformly to the target constitutive law. Mechanical priors at the reference configuration can therefore be enforced without selecting the nonlinear response away from that configuration. The architecture separates what is known exactly from linearized mechanics from what must be represented or learned at finite strains.\\
Several questions follow from this perspective. The present $C^0$-to-physical-$C^1$ mechanism does not control material tangents, and physical $C^2_{\mathrm{loc}}$ approximation will require additional regularity or structure. Quantitative approximation rates and bounds on the required number of Procrustes atoms are likewise open. The minorant representation suggests adaptive constructions which add atoms near states with large energy or stress residuals, but the approximation theory developed here does not address trainability, conditioning, or sample complexity. General material symmetry groups should be incorporated directly into finite smooth architectures, rather than only into the selection of a target lift. Finally, the passage from constitutive convergence to convergence of nonlinear equilibrium problems requires uniform growth, coercivity, and compactness conditions beyond the pointwise structural properties established here~\cite{Ball1976Polyconvexity,Ciarlet1988Elasticity,Dacorogna2008DirectMethods,GiaquintaModicaSoucek1989WeakDiffeomorphisms}. These problems concern different levels of the theory, but they share the same organizing principle: structure is imposed in the ambient representation, whereas approximation quality must ultimately be assessed through physical states and observable constitutive responses.

\section*{Acknowledgements}

The author thanks K.~A.~Kalina and F.~Dammaß for insightful discussions on polyconvex constitutive modeling.

\section*{Statements and Declarations}

\paragraph{Funding}
This work was supported by the European Research Council under the European Union's Horizon Europe research and innovation programme, grant agreement No.~101040238.

\paragraph{Competing interests}
The author has no relevant financial or non-financial interests to disclose.

\paragraph{Data availability}
No datasets were generated or analyzed during the current study.

\paragraph{Author contributions}
Matti Schneider: Conceptualization, Methodology, Formal analysis, Investigation, Writing -- original draft, Writing -- review and editing.

\paragraph{Use of generative AI and AI-assisted technologies}
During the preparation of this manuscript, the author used Microsoft Copilot for literature discovery, exploratory organization of the material, and language support. All mathematical arguments, literature references, and final formulations were independently verified and revised by the author, who takes full responsibility for the content.


\appendix

\section{Arguments for Section~\ref{sec:procrustes}} \label{apx:procrustes}

\subsection{Arguments for Proposition~\ref{prop:procrustes_lift_inheritance_properties}}
\label{apx:procrustes_lift_properties}

Let $G_0 : \mathcal{D} \rightarrow \R$ be a finite convex lift of the hyperelastic energy $W$. If $W$ is globally non-negative, define the convex lift
\begin{equation}\label{eq:procrustes_appendix_nonnegative_lift}
	G_1 := \max\{0,G_0\};
\end{equation}
otherwise, set $G_1 := G_0$. The pullback identity in eq.~\eqref{eq:procrustes_polyconvex_representation} implies
\begin{equation}\label{eq:procrustes_appendix_nonnegative_lift_pullback}
	G_1(\fM(\fF)) = W(\fF), \qquad \fF \in \GLp.
\end{equation}
If objectivity and the material symmetry group $\symmetrygroup$ are imposed, define
\begin{equation}\label{eq:procrustes_appendix_structure_preserving_lift}
	G(\fX) := \max_{\fQ \in \SO,\,\fR \in \symmetrygroup}G_1(\rho_{\fQ}\gamma_{\fR}\fX), \qquad \fX \in \mathcal{D}.
\end{equation}
Since $\symmetrygroup$ is a closed subgroup of the compact group $\SO$, it is compact. Moreover, the finite convex function $G_1$ is continuous on the open convex domain $\mathcal{D}$. The lifted actions are linear automorphisms of $\mathcal{D}$, and compactness of the acting groups therefore ensures that the maximum in eq.~\eqref{eq:procrustes_appendix_structure_preserving_lift} is attained. Linearity of the lifted actions implies that the function $G$ is finite and convex. Reparametrization of either group variable establishes the invariance, while eqs.~\eqref{eq:procrustes_minor_embedding_equivariance}, \eqref{eq:procrustes_objectivity}, and \eqref{eq:procrustes_material_symmetry} imply the identity
\begin{equation}\label{eq:procrustes_appendix_structure_preserving_lift_pullback}
	G(\fM(\fF)) = \max_{\fQ \in \SO,\,\fR \in \symmetrygroup}W(\fQ\fF\fR) = W(\fF).
\end{equation}
Omitting either group maximum leads to the corresponding individual invariance. Finally, every convex lift satisfies
\begin{equation}\label{eq:procrustes_appendix_lift_rest_state_energy}
	G(\fX_{\fI}) = G(\fM(\fI)) = W(\fI) = 0,
\end{equation}
as claimed.

\subsection{Arguments for Proposition~\ref{prop:procrustes_nondifferentiable_canonical_lift}}
\label{apx:procrustes_nondifferentiable_lift}

Consider the affine function
\begin{equation}\label{eq:procrustes_appendix_nondifferentiable_affine_minorant}
	a(\fF,\fH,J) := \tr\fF - J - 2.
\end{equation}
It satisfies $a(\fX_{\fI})=0$. Let $x,y,z>0$ denote the singular values of a deformation gradient $\fF$. The trace estimate $	\tr\fF \leq x+y+z$ implies
\begin{equation}\label{eq:procrustes_appendix_nondifferentiable_minorant_difference}
	W(\fF)-a(\fM(\fF)) \geq f(x,y,z), \qquad f(x,y,z) := x^2+y^2+z^2+xyz-x-y-z-2\log(xyz)-1.
\end{equation}
The function $f$ diverges at the boundary of $(0,\infty)^3$ and at infinity. At an interior critical point, the identity
\begin{equation}\label{eq:procrustes_appendix_nondifferentiable_critical_point}
	2x+yz-1-\frac{2}{x}=0, \qquad 2y+xz-1-\frac{2}{y}=0, \qquad 2z+xy-1-\frac{2}{z}=0
\end{equation}
holds. Subtracting the first two equations leads to $(x-y)(2-z+2/(xy))=0$. If $x\neq y$, then $z=2+2/(xy)>2$, which contradicts the third equation. The analogous pairwise arguments imply $x=y=z=:t$, and the critical-point equation reduces to
\begin{equation}\label{eq:procrustes_appendix_nondifferentiable_critical_polynomial}
	(t-1)(t+1)(t+2)=0.
\end{equation}
Thus, $(1,1,1)$ is the unique critical point and the global minimizer of the function $f$. Since $f(1,1,1)=0$, the affine function $a$ satisfies
\begin{equation}\label{eq:procrustes_appendix_nondifferentiable_affine_minorant_property}
	a(\fM(\fF)) \leq W(\fF), \qquad \fF \in \GLp.
\end{equation}
Affinity and the definition in eq.~\eqref{eq:procrustes_canonical_maximal_lift} therefore imply $a \leq G_{\max}$. The non-negativity of the hyperelastic energy similarly implies $0 \leq G_{\max}$, while the trivial representation of $\fX_{\fI}$ leads to $G_{\max}(\fX_{\fI}) \leq 0$. Hence, both affine functions support the canonical maximal lift at the lifted reference state, and their distinct slopes satisfy
\begin{equation}\label{eq:procrustes_appendix_nondifferentiable_distinct_subgradients}
	(\bm{0},\bm{0},0) \in \partial G_{\max}(\fX_{\fI}), \qquad (\fI,\bm{0},-1) \in \partial G_{\max}(\fX_{\fI}).
\end{equation}
The subdifferential is therefore not a singleton, as claimed.

\subsection{Arguments for Proposition~\ref{prop:procrustes_atom_properties}}
\label{apx:procrustes_atom_properties}

The Procrustes atom is the pointwise maximum of an attained compact family of affine functions and is therefore finite and convex. Continuity follows from finiteness on the open domain $\mathcal D$~\cite[Theorem~10.1]{Rockafellar1970ConvexAnalysis}. Reparametrizing the maximum by $\fQ \mapsto \fQ\fQ_0$ establishes objectivity. The singular-value representation in eq.~\eqref{eq:procrustes_atom_support_singular_values} follows directly from Lawrence et al.~\cite[Theorem~1]{LawrenceBernalWitzgall2019Kabsch}.\\
For the Davenport representation, let the unit quaternion $\fq=(\fv,q_0)\in\R^4$ represent the rotation
\begin{equation}\label{eq:procrustes_atom_appendix_quaternion_rotation}
	\fQ(\fq) := (q_0^2-\|\fv\|^2)\fI + 2\fv\fv^T + 2q_0[\fv]_{\times}.
\end{equation}
Direct substitution leads to the convention-dependent identity
\begin{equation}\label{eq:procrustes_atom_appendix_davenport_quadratic_form}
	\tr(\fQ(\fq)\fZ) = \fq^T\fK(\fZ)\fq.
\end{equation}
The Rayleigh--Ritz principle then yields eq.~\eqref{eq:procrustes_atom_davenport_eigenvalue}. Finally, the singular-value formula implies
\begin{equation}\label{eq:procrustes_atom_appendix_support_nonnegative}
	\sigma_1+\sigma_2-\sigma_3 \geq \sigma_1 \geq 0
\end{equation}
when the determinant is negative; the other case is immediate.

\subsection{Arguments for Corollary~\ref{cor:procrustes_atom_finite_approximation}}
\label{apx:procrustes_atom_universal_approximation}

Let $\mathcal K \subseteq \mathcal D$ be compact and let $\eps>0$. The representation in eq.~\eqref{eq:procrustes_atom_minorant_representation} provides, for every $\fX\in\mathcal K$, a Procrustes minorant $\pi_{\fX}$ satisfying
\begin{equation}\label{eq:procrustes_atom_appendix_pointwise_approximation}
	G(\fX)-\frac{\eps}{2}<\pi_{\fX}(\fX)\leq G(\fX).
\end{equation}
Continuity provides a neighborhood $\mathcal U_{\fX}$ on which $G-\eps<\pi_{\fX}\leq G$. A finite subcover $\mathcal U_{\fX_1},\ldots,\mathcal U_{\fX_N}$ of the compact set $\mathcal K$ leads to the architecture
\begin{equation}\label{eq:procrustes_atom_appendix_finite_architecture}
	G_{\fTheta} := \max_{i=1,\ldots,N}\pi_{\fX_i}.
\end{equation}
Every selected atom is a global minorant, and at least one of them approximates the function $G$ within $\eps$ at each point of $\mathcal K$. This proves eq.~\eqref{eq:procrustes_atom_uniform_lift_approximation}, as claimed.

\section{Arguments for Section~\ref{sec:smoothProcrustes}}
\label{apx:smoothProcrustes}

\subsection{Arguments for the auxiliary properties of the smoothed support}
\label{apx:smoothProcrustes_smoothed_support_properties}

The Davenport mapping is linear and satisfies
\begin{equation}\label{eq:smoothProcrustes_appendix_davenport_trace}
	\tr\fK(\fZ)=0
\end{equation}
and
\begin{equation}\label{eq:smoothProcrustes_appendix_davenport_frobenius_identity}
	\tr\bigl(\fK(\fZ_1)\fK(\fZ_2)\bigr)=4\fZ_1:\fZ_2.
\end{equation}
Jensen's inequality and eq.~\eqref{eq:smoothProcrustes_appendix_davenport_trace} imply the non-negativity of the smoothed support. Equality in the strict Jensen inequality occurs only if all eigenvalues of the symmetric Davenport matrix vanish. Equation~\eqref{eq:smoothProcrustes_appendix_davenport_frobenius_identity} then implies $\fZ=\bm{0}$, which proves eq.~\eqref{eq:smoothProcrustes_smoothed_support_zero_set}.\\
At the zero matrix, linearity of the Davenport mapping and eqs.~\eqref{eq:smoothProcrustes_appendix_davenport_trace} and \eqref{eq:smoothProcrustes_appendix_davenport_frobenius_identity} lead to
\begin{equation}\label{eq:smoothProcrustes_appendix_smoothed_support_local_jet}
	h_{\SO,\mu}(\bm{0})=0, \qquad Dh_{\SO,\mu}(\bm{0})=\bm{0}, \qquad D^2h_{\SO,\mu}(\bm{0})[\fZ_1,\fZ_2]=\frac{1}{\mu}\fZ_1:\fZ_2.
\end{equation}
Finally, the singular-value representation in eq.~\eqref{eq:procrustes_atom_support_singular_values} yields $h_{\SO}(\fZ)\geq\sigma_1\geq\|\fZ\|/\sqrt{3}$. Combining this inequality with eq.~\eqref{eq:smoothProcrustes_smoothed_support_estimate} establishes the linear growth bound in eq.~\eqref{eq:smoothProcrustes_smoothed_support_linear_growth}.

\subsection{Arguments for Corollary~\ref{cor:smoothProcrustes_controlled_orbit_leakage}}
\label{apx:smoothProcrustes_controlled_orbit_leakage}

Let $\mathcal{K} \subseteq \mathcal{D}$ be compact and select $\zeta > 0$ such that
\begin{equation}\label{eq:smoothProcrustes_appendix_controlled_leakage_auxiliary_margin}
	3\zeta<\eps, \qquad \zeta<\alpha.
\end{equation}
Corollary~\ref{cor:procrustes_atom_finite_approximation} provides Procrustes minorants $\pi_1,\ldots,\pi_N$ whose hard maximum $H$ satisfies
\begin{equation}\label{eq:smoothProcrustes_appendix_controlled_leakage_hard_approximation}
	0\leq G_0(\fX)-H(\fX)<\zeta, \qquad \fX \in \mathcal{K}.
\end{equation}
Since $G_0$ vanishes on $\mathcal{O}_{\fI}$, every selected minorant is non-positive there. Choose the inner smoothing parameters such that
\begin{equation}\label{eq:smoothProcrustes_appendix_controlled_leakage_inner_parameter_choice}
	\max_i \mu_i\log 4<\zeta.
\end{equation}
The atomwise estimate in eq.~\eqref{eq:smoothProcrustes_smoothed_atom_estimate} then implies that the smoothed atoms remain non-positive on the orbit and that their positive-part maximum differs from $\max\{0,H\}$ by less than $\zeta$. Choose the outer smoothing parameter such that
\begin{equation}\label{eq:smoothProcrustes_appendix_controlled_leakage_outer_parameter_choice}
	\tau\log(N + 1)<\zeta.
\end{equation}
The estimate in eq.~\eqref{eq:smoothProcrustes_nonnegative_architecture_estimate} implies both
\begin{equation}\label{eq:smoothProcrustes_appendix_controlled_leakage_final_approximation}
	\sup_{\fX \in \mathcal{K}}|\widehat G_{\fTheta}(\fX)-G_0(\fX)|<3\zeta<\eps
\end{equation}
and
\begin{equation}\label{eq:smoothProcrustes_appendix_controlled_leakage_final_orbit_bound}
	\sup_{\fX \in \mathcal{O}_{\fI}}\widehat G_{\fTheta}(\fX)<\zeta<\alpha,
\end{equation}
as claimed.

\section{Arguments for Section~\ref{sec:physicalC1}}
\label{apx:physicalC1}

\subsection{Arguments for Lemma~\ref{lem:physicalC1_projected_subgradients}}
\label{apx:physicalC1_projected_subgradients}

Let $\fp \in \partial G(\fM(\fF))$ and $\fH \in \R^{3 \times 3}$. Applying the subgradient inequality to the minor tuple $\fM(\fF + t \, \fH)$ leads to
\begin{equation}\label{eq:physicalC1_appendix_pullback_subgradient_inequality}
	W(\fF + t \, \fH) - W(\fF) \geq \fp : \bigl(\fM(\fF + t \, \fH) - \fM(\fF)\bigr).
\end{equation}
Division by positive and negative values of $t$ and passage to the corresponding one-sided limits imply the directional identity
\begin{equation}\label{eq:physicalC1_appendix_projected_subgradient_directional_identity}
	D_{\fF}W(\fF) : \fH = \fp : D\fM(\fF)[\fH] = \bigl(D\fM(\fF)^*\fp\bigr) : \fH.
\end{equation}
Since the direction $\fH$ and the ambient subgradient $\fp$ were arbitrary, eqs.~\eqref{eq:physicalC1_projected_subgradients_identity} and \eqref{eq:physicalC1_projected_subgradients_set} follow, as claimed.

\subsection{Arguments for Proposition~\ref{prop:physicalC1_projected_gradient_convergence}}
\label{apx:physicalC1_projected_gradient_convergence}

Let $K_F \subseteq \GLp$ be compact and define its compact minor image by
\begin{equation}\label{eq:physicalC1_appendix_compact_minor_image}
	K_M := \fM(K_F).
\end{equation}
Choose a compact convex neighborhood $\widetilde K_M \subseteq \mathcal{D}$ satisfying the inclusion
\begin{equation}\label{eq:physicalC1_appendix_compact_minor_neighborhood}
	K_M \subseteq \operatorname{int}\widetilde K_M.
\end{equation}
The locally uniform convergence in eq.~\eqref{eq:physicalC1_lift_convergence} implies the existence of $M>0$ satisfying
\begin{equation}\label{eq:physicalC1_appendix_uniform_function_bound}
	\sup_{n \in \N_{>0}}\sup_{\fX \in \widetilde K_M}|G_n(\fX)| \leq M.
\end{equation}
Set $r := \frac{1}{2}\operatorname{dist}(K_M,\mathcal{X}\setminus\operatorname{int}\widetilde K_M)>0$. For every $\fX \in K_M$ and every unit vector $\fe \in \mathcal{X}$, convexity leads to
\begin{equation}\label{eq:physicalC1_appendix_directional_gradient_bound}
	DG_n(\fX):\fe \leq \frac{G_n(\fX+r\fe)-G_n(\fX)}{r} \leq \frac{2M}{r}.
\end{equation}
Applying the same estimate to $-\fe$ yields the uniform gradient bound
\begin{equation}\label{eq:physicalC1_appendix_uniform_gradient_bound}
	\sup_{n \in \N_{>0}}\sup_{\fX \in K_M}\|DG_n(\fX)\| \leq \frac{2M}{r}.
\end{equation}

Consider an arbitrary sequence $\fF_n \in K_F$ satisfying $\fF_n \rightarrow \fF \in K$ and define
\begin{equation}\label{eq:physicalC1_appendix_ambient_gradient_sequence}
	\fp_n := DG_n(\fM(\fF_n)).
\end{equation}
The bound in eq.~\eqref{eq:physicalC1_appendix_uniform_gradient_bound} ensures that every subsequence of $(\fp_n)$ contains a convergent further subsequence. The limiting inclusion may be viewed as the outer-subdifferential convergence statement in Rockafellar~\cite[Theorem~24.5]{Rockafellar1970ConvexAnalysis}. In the present setting, it follows directly from the inequalities
\begin{equation}\label{eq:physicalC1_appendix_moving_subgradient_inequality}
	G_n(\fY) \geq G_n(\fM(\fF_n)) + \fp_n : (\fY - \fM(\fF_n)), \qquad \fY \in \mathcal{D}.
\end{equation}
For any convergence $\fp_n \rightarrow \fp$, passage to the limit for fixed $\fY \in \mathcal{D}$ yields the inclusion
\begin{equation}\label{eq:physicalC1_appendix_limiting_subgradient}
	\fp \in \partial G(\fM(\fF)).
\end{equation}
Lemma~\ref{lem:physicalC1_projected_subgradients} identifies the projection of every possible limiting subgradient. The continuity of $D\fM$ therefore leads to the convergence
\begin{equation}\label{eq:physicalC1_appendix_sequential_projected_convergence}
	D\fM(\fF_n)^*DG_n(\fM(\fF_n)) \longrightarrow D_{\fF}(G \circ \fM)(\fF).
\end{equation}
Indeed, every subsequence possesses a further subsequence with the limit in eq.~\eqref{eq:physicalC1_appendix_sequential_projected_convergence}, and this limit is independent of the selected ambient cluster point.\\
If the convergence in eq.~\eqref{eq:physicalC1_projected_gradient_convergence} were not uniform on $K_F$, there would be a sequence $\fF_n \in K_F$ for which the projected-gradient error remains bounded below by a positive constant. Compactness provides a convergent subsequence, whereas eq.~\eqref{eq:physicalC1_appendix_sequential_projected_convergence} and the continuity of $D_{\fF}(G \circ \fM)$ imply that the corresponding error converges to zero. This contradiction proves uniform convergence on $K$. Since the compact set $K_F \subseteq \GLp$ was arbitrary, the locally uniform convergence follows, as claimed.

\section{Arguments for Section~\ref{sec:normalizedProcrustes}}
\label{sec:arguments_normalizedProcrustes}

\subsection{Arguments for Proposition~\ref{prop:normalizedProcrustes_reference_branches}}
\label{apx:normalizedProcrustes_reference_branches}

We first establish the exact realization of small reference stresses. For the physical pullback of the atom in eq.~\eqref{eq:normalizedProcrustes_reference_atom}, differentiation at the reference configuration leads to the identity
\begin{equation}\label{eq:arguments_normalizedProcrustes_atom_reference_stress_formula}
	\fP^{\mathrm{atom}}(\fA,c) = Dh_{\SO,\mu}(\fA^T)\fA + c \, \fI.
\end{equation}
Indeed, for every increment $\fH \in \R^{3 \times 3}$, the chain rule and the derivative of the determinant imply the identity
\begin{equation}\label{eq:arguments_normalizedProcrustes_atom_reference_stress_directional}
	D_{\fF}(G^{\mathrm{atom}}_{\fA,c,d} \circ \fM)(\fI)[\fH] = Dh_{\SO,\mu}(\fA^T):(\fH\fA^T) + c \, \tr\fH = \bigl(Dh_{\SO,\mu}(\fA^T)\fA + c \, \fI\bigr):\fH.
\end{equation}

Let $\mathcal{S} \subseteq V$ be compact and select $\zeta \in \R$ such that $\fS - \zeta \, \fI \succ 0$ for every $\fS \in \mathcal{S}$. Define the positive-definite symmetric matrix
\begin{equation}\label{eq:arguments_normalizedProcrustes_reference_parameter}
	\fN_0(\fS) := \sqrt{\mu} \, (\fS - \zeta \, \fI)^{1/2}, \qquad \fS \in \mathcal{S}.
\end{equation}
For $\kappa \neq 0$ and $\fN \in V$, introduce the scaled stress map
\begin{equation}\label{eq:arguments_normalizedProcrustes_scaled_stress_mapping}
	\Phi(\kappa,\fN) := \kappa^{-2}\fP^{\mathrm{atom}}(\kappa \, \fN,\kappa^2 \, \zeta).
\end{equation}
Equation~\eqref{eq:arguments_normalizedProcrustes_atom_reference_stress_formula} yields the representation
\begin{equation}\label{eq:arguments_normalizedProcrustes_scaled_stress_representation}
	\Phi(\kappa,\fN) = \left(\frac{1}{\kappa}Dh_{\SO,\mu}(\kappa \, \fN^T)\right)\fN + \zeta \, \fI.
\end{equation}
The vanishing gradient in eq.~\eqref{eq:smoothProcrustes_smoothed_support_gradient_at_zero} permits the integral identity
\begin{equation}\label{eq:arguments_normalizedProcrustes_scaled_gradient_integral}
	\frac{1}{\kappa}Dh_{\SO,\mu}(\kappa \, \fN^T) = \int_0^1 D^2h_{\SO,\mu}(t\kappa \, \fN^T)[\fN^T] \, dt.
\end{equation}
Since the smoothed support is analytic, the right-hand side of eq.~\eqref{eq:arguments_normalizedProcrustes_scaled_gradient_integral} is continuously differentiable with respect to $(\kappa,\fN)$ across $\kappa = 0$. The Hessian identity in eq.~\eqref{eq:smoothProcrustes_smoothed_support_hessian_at_zero} therefore establishes the continuously differentiable extension
\begin{equation}\label{eq:arguments_normalizedProcrustes_scaled_stress_extension}
	\Phi(0,\fN) := \frac{1}{\mu}\fN^T\fN + \zeta \, \fI.
\end{equation}
For symmetric $\fN$, objectivity of the physical atom implies that the reference stress is symmetric. Hence, the extended map $\Phi$ acts from a neighborhood of $\{0\} \times \fN_0(\mathcal{S})$ in $\R \times V$ into $V$.

The definition in eq.~\eqref{eq:arguments_normalizedProcrustes_reference_parameter} implies the identity
\begin{equation}\label{eq:arguments_normalizedProcrustes_scaled_stress_base_point}
	\Phi(0,\fN_0(\fS)) = \frac{1}{\mu}\fN_0(\fS)^T\fN_0(\fS) + \zeta \, \fI = \fS, \qquad \fS \in \mathcal{S}.
\end{equation}
The derivative with respect to the symmetric parameter $\fN$ is the Lyapunov operator
\begin{equation}\label{eq:arguments_normalizedProcrustes_lyapunov_operator}
	D_{\fN}\Phi(0,\fN_0(\fS))[\fX] = \mathcal L_{\fN_0(\fS)}(\fX) := \frac{1}{\mu}\bigl(\fX\fN_0(\fS) + \fN_0(\fS)\fX\bigr), \qquad \fX \in V.
\end{equation}
If $\lambda_1,\lambda_2,\lambda_3 > 0$ are the eigenvalues of $\fN_0(\fS)$, the coefficients of the Lyapunov operator in the associated orthonormal basis of $V$ are $(\lambda_i + \lambda_j)/\mu$. Thus, the operator in eq.~\eqref{eq:arguments_normalizedProcrustes_lyapunov_operator} is an isomorphism from $V$ onto $V$. Choose a bounded open neighborhood $\mathcal O_{\mathcal S} \subseteq V$ of $\mathcal S$ whose closure satisfies
\begin{equation}\label{eq:arguments_normalizedProcrustes_stress_parameter_neighborhood}
	\fS - \zeta \, \fI \succ 0, \qquad \fS \in \overline{\mathcal O_{\mathcal S}}.
\end{equation}
The mapping $\fN_0$ extends smoothly to $\mathcal O_{\mathcal S}$, and compactness of its closure implies
\begin{equation}\label{eq:arguments_normalizedProcrustes_uniform_lyapunov_inverse}
	m_{\mathcal S} := \inf_{\fS \in \overline{\mathcal O_{\mathcal S}}}\lambda_{\min}(\fN_0(\fS)) > 0, \qquad \|\mathcal L_{\fN_0(\fS)}^{-1}\| \leq \frac{\mu}{2m_{\mathcal S}}.
\end{equation}
Define
\begin{equation}\label{eq:arguments_normalizedProcrustes_implicit_function_mapping}
	\mathcal G(\kappa,\fN,\fS) := \Phi(\kappa,\fN) - \fS, \qquad \mathcal L_{\fS} := D_{\fN}\mathcal G(0,\fN_0(\fS),\fS).
\end{equation}
The derivative $D_{\fN}\mathcal G$ is uniformly continuous on a compact neighborhood of the solution graph over $\overline{\mathcal O_{\mathcal S}}$. Hence, there are $r>0$ and $\kappa_{\mathcal S}>0$ such that
\begin{equation}\label{eq:arguments_normalizedProcrustes_uniform_contraction_derivative}
	\left\|\mathbb{I}_V - \mathcal L_{\fS}^{-1}D_{\fN}\mathcal G(\kappa,\fN,\fS)\right\| \leq \frac{1}{2}
\end{equation}
whenever $|\kappa|<\kappa_{\mathcal S}$, $\fS \in \overline{\mathcal O_{\mathcal S}}$, and $\|\fN-\fN_0(\fS)\|\leq r$. After reducing $\kappa_{\mathcal S}$ if necessary, the mappings
\begin{equation}\label{eq:arguments_normalizedProcrustes_uniform_newton_mapping}
	\mathcal T_{\kappa,\fS}(\fN) := \fN - \mathcal L_{\fS}^{-1}\mathcal G(\kappa,\fN,\fS)
\end{equation}
map the closed balls $\overline B_r(\fN_0(\fS))$ into themselves. The contraction principle provides a unique solution in each such ball for every $(\kappa,\fS) \in (-\kappa_{\mathcal S},\kappa_{\mathcal S}) \times \overline{\mathcal O_{\mathcal S}}$. The ordinary implicit-function theorem and this uniform uniqueness show that the solutions define a jointly continuously differentiable mapping
\begin{equation}\label{eq:arguments_normalizedProcrustes_small_stress_parameter_mapping}
	\fN : (-\kappa_{\mathcal S},\kappa_{\mathcal S}) \times \mathcal O_{\mathcal S} \rightarrow V.
\end{equation}
satisfying $\fN(0,\fS) = \fN_0(\fS)$ and the exact stress identity
\begin{equation}\label{eq:arguments_normalizedProcrustes_exact_small_stress}
	\fP^{\mathrm{atom}}(\kappa \, \fN(\kappa,\fS),\kappa^2 \, \zeta) = \kappa^2 \, \fS, \qquad |\kappa| < \kappa_{\mathcal S}, \quad \fS \in \mathcal{S}.
\end{equation}
In particular, the parameters
\begin{equation}\label{eq:arguments_normalizedProcrustes_small_stress_parameters}
	\fA_{\kappa,\fS} := \kappa \, \fN(\kappa,\fS), \qquad c_{\kappa,\fS} := \kappa^2 \, \zeta
\end{equation}
satisfy the first two uniform estimates in eq.~\eqref{eq:normalizedProcrustes_small_stress_estimates}.

We next derive the intrinsic stiffness of a branch. The second derivative of the physical atom at the reference configuration is
\begin{equation}\label{eq:arguments_normalizedProcrustes_atom_reference_hessian_formula}
	D_{\fF}^2(G^{\mathrm{atom}}_{\fA,c,d} \circ \fM)(\fI)[\fH,\fK] = D^2h_{\SO,\mu}(\fA^T)[\fH\fA^T,\fK\fA^T] + c \, D^2\det(\fI)[\fH,\fK].
\end{equation}
Using the parameterization in eq.~\eqref{eq:arguments_normalizedProcrustes_small_stress_parameters}, the identity in eq.~\eqref{eq:arguments_normalizedProcrustes_atom_reference_hessian_formula} becomes
\begin{equation}\label{eq:arguments_normalizedProcrustes_atom_hessian_factorization}
	\mathbb{C}^{\mathrm{atom}}(\fA_{\kappa,\fS},c_{\kappa,\fS}) = \kappa^2 \, \widehat{\mathbb{C}}^{\mathrm{atom}}(\kappa,\fS),
\end{equation}
where the self-adjoint operator $\widehat{\mathbb{C}}^{\mathrm{atom}}(\kappa,\fS) \in \mathcal{L}_{\mathrm{sa}}(V)$ is defined by
\begin{equation}\label{eq:arguments_normalizedProcrustes_rescaled_atom_hessian}
	\fH : \widehat{\mathbb{C}}^{\mathrm{atom}}(\kappa,\fS) : \fK := D^2h_{\SO,\mu}(\kappa \, \fN(\kappa,\fS)^T)[\fH\fN(\kappa,\fS)^T,\fK\fN(\kappa,\fS)^T] + \zeta \, D^2\det(\fI)[\fH,\fK]
\end{equation}
for $\fH,\fK \in V$. The analyticity of the smoothed support and the continuously differentiable parameter mapping in eq.~\eqref{eq:arguments_normalizedProcrustes_small_stress_parameter_mapping} imply that $\widehat{\mathbb{C}}^{\mathrm{atom}}$ is continuously differentiable. Compactness of $\mathcal{S}$ then establishes the third uniform estimate in eq.~\eqref{eq:normalizedProcrustes_small_stress_estimates}.

We apply the preceding construction to the seven stress directions used in the pooled reference branch. Let $\mathcal{U} \subseteq \mathcal{L}_{\mathrm{sa}}(V)$ be a bounded open neighborhood of $\mathbb{C}_*$ whose closure consists of positive-definite operators. The positive square-root mapping is continuously differentiable on this cone, and the set
\begin{equation}\label{eq:arguments_normalizedProcrustes_simplex_stress_family}
	\mathcal{S}_{\mathcal U} := \left\{\fS_i(\mathbb{D}) \;\middle|\; \mathbb{D} \in \overline{\mathcal{U}}, \quad i = 1,\ldots,7\right\}
\end{equation}
is compact in $V$. For each $\mathbb{D} \in \mathcal{U}$, normalize the seven corresponding atoms to have equal value zero at $\fX_{\fI}$ and pool them with $\tau_\kappa = \kappa^4$.

For differentiable scalar functions $g_1,\ldots,g_N$, the normalized log-sum-exp function satisfies the Hessian identity
\begin{equation}\label{eq:arguments_normalizedProcrustes_lse_hessian_formula}
	D^2\operatorname{LSE}_{\tau,N}(g_1,\ldots,g_N) = \sum_{i = 1}^N w_iD^2g_i + \frac{1}{\tau}\left(\sum_{i = 1}^N w_iDg_i \otimes Dg_i - \overline{Dg} \otimes \overline{Dg}\right),
\end{equation}
where
\begin{equation}\label{eq:arguments_normalizedProcrustes_lse_weights}
	w_i := \frac{\exp(g_i/\tau)}{\sum_{j = 1}^N\exp(g_j/\tau)}, \qquad \overline{Dg} := \sum_{i = 1}^Nw_iDg_i.
\end{equation}
At the lifted reference state, all seven branch values agree, so $w_i = 1/7$. Moreover, eqs.~\eqref{eq:arguments_normalizedProcrustes_exact_small_stress} and \eqref{eq:normalizedProcrustes_stress_direction_identities} imply the identities
\begin{equation}\label{eq:arguments_normalizedProcrustes_pooled_reference_gradient_data}
	D_{\fF}W_i^{\mathrm{atom}}(\fI) = \kappa^2 \, \fS_i(\mathbb{D}), \qquad \overline{Dg} = \frac{\kappa^2}{7}\sum_{i = 1}^7\fS_i(\mathbb{D}) = \bm{0}.
\end{equation}
The covariance part of eq.~\eqref{eq:arguments_normalizedProcrustes_lse_hessian_formula} is therefore exactly
\begin{equation}\label{eq:arguments_normalizedProcrustes_exact_covariance_stiffness}
	\frac{1}{7\tau_\kappa}\sum_{i = 1}^7\kappa^2 \, \fS_i(\mathbb{D}) \otimes \kappa^2 \, \fS_i(\mathbb{D}) = \mathbb{D}.
\end{equation}
The remaining intrinsic contribution is
\begin{equation}\label{eq:arguments_normalizedProcrustes_intrinsic_stiffness_formula}
	\mathbb{C}^{\mathrm{int}}(\kappa,\mathbb{D}) := \frac{1}{7}\sum_{i = 1}^7\mathbb{C}^{\mathrm{atom}}\bigl(\fA_{\kappa,\fS_i(\mathbb{D})},c_{\kappa,\fS_i(\mathbb{D})}\bigr).
\end{equation}
Equation~\eqref{eq:arguments_normalizedProcrustes_atom_hessian_factorization} yields the exact factorization
\begin{equation}\label{eq:arguments_normalizedProcrustes_intrinsic_stiffness_factorization}
	\mathbb{C}^{\mathrm{int}}(\kappa,\mathbb{D}) = \kappa^2 \, \widehat{\mathbb{C}}^{\mathrm{int}}(\kappa,\mathbb{D}), \qquad \widehat{\mathbb{C}}^{\mathrm{int}}(\kappa,\mathbb{D}) := \frac{1}{7}\sum_{i = 1}^7\widehat{\mathbb{C}}^{\mathrm{atom}}\bigl(\kappa,\fS_i(\mathbb{D})\bigr).
\end{equation}
The operator-valued function $\widehat{\mathbb{C}}^{\mathrm{int}}$ is continuously differentiable and takes values in $\mathcal{L}_{\mathrm{sa}}(V)$. This proves the decomposition and scaling asserted in eqs.~\eqref{eq:normalizedProcrustes_reference_stiffness_decomposition} and \eqref{eq:normalizedProcrustes_intrinsic_stiffness_scaling}.

It remains to correct the order-$\kappa^2$ intrinsic contribution exactly. Define the continuously differentiable mapping
\begin{equation}\label{eq:arguments_normalizedProcrustes_stiffness_equation}
	\mathcal F : (-\kappa_{\mathcal S},\kappa_{\mathcal S}) \times \mathcal{U} \rightarrow \mathcal{L}_{\mathrm{sa}}(V), \qquad \mathcal F(\kappa,\mathbb{D}) := \mathbb{D} + \mathbb{C}^{\mathrm{int}}(\kappa,\mathbb{D}) - \mathbb{C}_*.
\end{equation}
The factorization in eq.~\eqref{eq:arguments_normalizedProcrustes_intrinsic_stiffness_factorization} implies the identities
\begin{equation}\label{eq:arguments_normalizedProcrustes_stiffness_ift_data}
	\mathcal F(0,\mathbb{C}_*) = 0, \qquad D_{\mathbb{D}}\mathcal F(0,\mathbb{C}_*) = \mathbb{I}_{\mathcal{L}_{\mathrm{sa}}(V)}.
\end{equation}
The implicit-function theorem on the finite-dimensional space $\mathcal{L}_{\mathrm{sa}}(V)$ therefore provides $\kappa_0 > 0$ and a continuously differentiable curve $\mathbb{D}_\kappa \in \mathcal{U}$ satisfying
\begin{equation}\label{eq:arguments_normalizedProcrustes_exact_stiffness_correction}
	\mathbb{D}_0 = \mathbb{C}_*, \qquad \mathbb{D}_\kappa + \mathbb{C}^{\mathrm{int}}(\kappa,\mathbb{D}_\kappa) = \mathbb{C}_*, \qquad |\kappa| < \kappa_0.
\end{equation}
Since the positive-definite cone is open in $\mathcal{L}_{\mathrm{sa}}(V)$ and $\mathbb{D}_\kappa \rightarrow \mathbb{C}_*$, the corrected operator $\mathbb{D}_\kappa$ remains positive definite for sufficiently small $|\kappa|$. Equations~\eqref{eq:arguments_normalizedProcrustes_exact_covariance_stiffness}, \eqref{eq:arguments_normalizedProcrustes_intrinsic_stiffness_formula}, and \eqref{eq:arguments_normalizedProcrustes_exact_stiffness_correction} establish the prescribed reference Hessian.

Let $\mathcal K \subseteq \mathcal D$ be compact and abbreviate $\fN_{i,\kappa} := \fN(\kappa,\fS_i(\mathbb D_\kappa))$. The normalization of the $i$th branch at $\fX_{\fI}$ leads to
\begin{equation}\label{eq:arguments_normalizedProcrustes_normalized_branch_representation}
	G_{i,\kappa,\mathbb D_\kappa}^{\mathrm{atom}}(\fF,\fH,J) = h_{\SO,\mu}(\kappa \, \fF\fN_{i,\kappa}^T) - h_{\SO,\mu}(\kappa \, \fN_{i,\kappa}^T) + \kappa^2\zeta(J - 1).
\end{equation}
The matrices $\fN_{i,\kappa}$ remain in a compact subset of $V$, and the first minor component remains bounded on $\mathcal K$. Since $h_{\SO,\mu}(\bm{0})=0$, $Dh_{\SO,\mu}(\bm{0})=\bm{0}$, and the Hessian is bounded on a fixed neighborhood of the origin, Taylor's formula yields
\begin{equation}\label{eq:arguments_normalizedProcrustes_uniform_branch_value_bound}
	\sup_{\fX \in \mathcal K}|G_{i,\kappa,\mathbb D_\kappa}^{\mathrm{atom}}(\fX)| \leq C_{\mathcal K}\kappa^2, \qquad i = 1,\ldots,7.
\end{equation}
The normalized log-sum-exp differs from the largest branch value by at most $\kappa^4\log 7$. Therefore,
\begin{equation}\label{eq:arguments_normalizedProcrustes_reference_lift_smallness}
	\sup_{\fX \in \mathcal K}|G_\kappa^{\mathrm{ref}}(\fX)| \leq C_{\mathcal K}\kappa^2 + \kappa^4\log 7,
\end{equation}
which establishes the locally uniform convergence.\\
The objectivity of the physical reference energy and the first identity in eq.~\eqref{eq:normalizedProcrustes_reference_branches_jet} imply the identity
\begin{equation}\label{eq:arguments_normalizedProcrustes_reference_rotation_zero}
	W_\kappa^{\mathrm{ref}}(\fQ) = W_\kappa^{\mathrm{ref}}(\fI) = 0, \qquad \fQ \in \SO.
\end{equation}
For the local positivity, fix $0 < \kappa < \kappa_0$ and write the polar decomposition as $\fF = \fQ\fU$. Objectivity implies $W_\kappa^{\mathrm{ref}}(\fF)=W_\kappa^{\mathrm{ref}}(\fU)$, while $\fU-\fI \in V$. The stress-free reference condition and the prescribed stiffness therefore imply the expansion
\begin{equation}\label{eq:arguments_normalizedProcrustes_reference_local_expansion}
	W_\kappa^{\mathrm{ref}}(\fF) = \frac{1}{2}(\fU - \fI) : \mathbb{C}_* : (\fU - \fI) + o(\|\fU - \fI\|^2).
\end{equation}
Let $c_* > 0$ denote the smallest eigenvalue of $\mathbb{C}_*$ on $V$. The remainder in eq.~\eqref{eq:arguments_normalizedProcrustes_reference_local_expansion} provides a radius $r_\kappa > 0$ such that the estimate
\begin{equation}\label{eq:arguments_normalizedProcrustes_reference_local_lower_bound}
	W_\kappa^{\mathrm{ref}}(\fF) \geq \frac{c_*}{4}\|\fU - \fI\|^2
\end{equation}
holds whenever $\|\fU - \fI\| < r_\kappa$. Hence, the objective open set
\begin{equation}\label{eq:arguments_normalizedProcrustes_reference_objective_neighborhood}
	\mathcal{U}_\kappa := \left\{\fF \in \GLp \;\middle|\; \|(\fF^T\fF)^{1/2} - \fI\| < r_\kappa\right\}
\end{equation}
is a neighborhood of $\SO$, and the estimate in eq.~\eqref{eq:arguments_normalizedProcrustes_reference_local_lower_bound} is strict on $\mathcal{U}_\kappa \setminus \SO$, as claimed.

\subsection{Arguments for Lemma~\ref{lem:normalizedProcrustes_barrier}}
\label{apx:normalizedProcrustes_barrier}

The two terms in the barrier are analytic, convex, and non-negative. Bi-invariance of the smoothed support implies objectivity and isotropy. If the physical barrier vanishes, then
\begin{equation}\label{eq:arguments_normalizedProcrustes_barrier_zero_conditions}
	\fF = \cof\fF, \qquad \det\fF = 1.
\end{equation}
The cofactor identity leads to $\fF^T\fF =  \fI$, and the positive determinant implies $\fF \in \SO$. The converse is immediate.\\
Consider a bounded sublevel of the barrier. The volumetric term provides constants $0 < J_- \leq J_+ < \infty$ such that $J_- \leq \det\fF \leq J_+$. The linear growth estimate in eq.~\eqref{eq:smoothProcrustes_smoothed_support_linear_growth} provides a constant $C > 0$ with $\|\fF - \cof\fF\| \leq C$. If $\sigma_1,\sigma_2,\sigma_3$ are the singular values and $J := \det\fF$, a compatible singular-value decomposition of $\fF$ and $\cof\fF$ shows that the corresponding diagonal entries are $\sigma_i$ and $J/\sigma_i$. Consequently, the Frobenius bound yields the inequalities
\begin{equation}\label{eq:arguments_normalizedProcrustes_singular_value_difference}
	\left|\sigma_i - \frac{J}{\sigma_i}\right| \leq C, \qquad i = 1,2,3.
\end{equation}
The upper inequality in eq.~\eqref{eq:arguments_normalizedProcrustes_singular_value_difference} implies
\begin{equation}\label{eq:arguments_normalizedProcrustes_singular_value_upper_bound}
	\sigma_i^2 - C\sigma_i - J_+ \leq 0, \qquad i = 1,2,3,
\end{equation}
and hence a common upper bound $\sigma_i \leq M$. The determinant lower bound then yields
\begin{equation}\label{eq:arguments_normalizedProcrustes_singular_value_lower_bound}
	\sigma_i = \frac{J}{\sigma_j\sigma_k} \geq \frac{J_-}{M^2}, \qquad \{i,j,k\} = \{1,2,3\}.
\end{equation}
Thus, every bounded sublevel is contained in a compact subset of $\GLp$. Since the physical barrier is continuous, its sublevels are closed, which proves coercivity.

\subsection{Exact smooth maximum}
\label{apx:normalizedProcrustes_exact_maximum}

Let $\vartheta \in C_c^\infty((-1,1))$ be non-negative, even, and normalized, and set
\begin{equation}\label{eq:arguments_normalizedProcrustes_regularized_absolute_value}
	\vartheta_\delta(r) := \delta^{-1}\vartheta(r/\delta), \qquad \varphi_\delta(s) := \int_{\R}|s-r|\vartheta_\delta(r) \, dr.
\end{equation}
The function $\varphi_\delta$ is smooth, even, convex, satisfies $|\varphi_\delta'| \leq 1$, and agrees with the absolute value for $|s| \geq \delta$. These properties directly imply eqs.~\eqref{eq:normalizedProcrustes_exact_maximum_bounds} and \eqref{eq:normalizedProcrustes_exact_maximum_selection}.

\subsection{Arguments for Proposition~\ref{prop:normalizedProcrustes_assembly}}
\label{apx:normalizedProcrustes_assembly}

Let $(\mathcal{K}_n)$ be a compact exhaustion of $\mathcal{D}$ containing the lifted rotation orbit. Select $\kappa_n\downarrow0$ such that
\begin{equation}\label{eq:arguments_normalizedProcrustes_reference_smallness}
	\sup_{\fX \in \mathcal{K}_n}|G_{\kappa_n}^{\mathrm{ref}}(\fX)|<\frac{1}{n}.
\end{equation}
Let $\mathcal{U}_n$ be the positivity neighborhood from Proposition~\ref{prop:normalizedProcrustes_reference_branches}. Coercivity and the exact zero set of the barrier imply the separation
\begin{equation}\label{eq:arguments_normalizedProcrustes_barrier_separation}
	\beta_n := \inf_{\fF \in \GLp \setminus \mathcal{U}_n}W^{\mathrm{bar}}(\fF)>0.
\end{equation}
Indeed, if $\beta_n=0$, there is a sequence $(\fF_j)$ in $\GLp\setminus\mathcal U_n$ satisfying $W^{\mathrm{bar}}(\fF_j)\rightarrow0$. Constitutive coercivity places the sequence in a compact subset of $\GLp$ after omission of finitely many terms. A convergent subsequence has a limit $\fF_* \in \GLp\setminus\mathcal U_n$. Continuity and eq.~\eqref{eq:normalizedProcrustes_barrier_zero_set} imply $\fF_*\in\SO\subseteq\mathcal U_n$, which is a contradiction.
Choose $\gamma_n > 0$ such that $\gamma_n < 1/n$ and the estimates
\begin{equation}\label{eq:arguments_normalizedProcrustes_barrier_weight_choice}
	\gamma_n \, \beta_n < \frac{1}{n}, \qquad \gamma_n \, \sup_{\fX \in \mathcal{K}_n}G^{\mathrm{bar}}(\fX) < \frac{1}{n}
\end{equation}
hold. Set
\begin{equation}\label{eq:arguments_normalizedProcrustes_gap_parameters}
	q_n := \gamma_n\beta_n, \qquad \eta_n := \frac{q_n}{2}, \qquad \delta_n := \frac{q_n}{8}, \qquad \alpha_n := \frac{q_n}{8}.
\end{equation}
Corollary~\ref{cor:smoothProcrustes_controlled_orbit_leakage} provides a globally non-negative bulk lift satisfying
\begin{equation}\label{eq:arguments_normalizedProcrustes_bulk_estimates}
	\sup_{\fX \in \mathcal{K}_n}|G_n^{\mathrm{bulk}}(\fX)-G_0(\fX)|<\frac{1}{n}, \qquad \sup_{\fX \in \mathcal{O}_{\fI}}G_n^{\mathrm{bulk}}(\fX)<\alpha_n.
\end{equation}
On the lifted rotation orbit, the reference branch vanishes, whereas the outer branch satisfies the estimate
\begin{equation}\label{eq:arguments_normalizedProcrustes_reference_branch_gap}
	G_n^{\mathrm{bulk}}(\fX) + \gamma_n \, G^{\mathrm{bar}}(\fX) - \eta_n < -\frac{3q_n}{8} < -\delta_n, \qquad \fX \in \mathcal{O}_{\fI}.
\end{equation}
The exact selection property in eq.~\eqref{eq:normalizedProcrustes_exact_maximum_selection} and compactness of the lifted rotation orbit therefore imply that the final assembled lift agrees with the reference branch on an open neighborhood of the orbit. Consequently, the complete reference jet is preserved. Outside $\mathcal{U}_n$, the outer branch satisfies
\begin{equation}\label{eq:arguments_normalizedProcrustes_outer_branch_positivity}
	(G_n^{\mathrm{bulk}} + \gamma_n \, G^{\mathrm{bar}} - \eta_n)(\fM(\fF)) \geq \frac{q_n}{2}>0.
\end{equation}
The global sign and the exact zero set follow from three cases. If $\fF \in \SO$, exact selection yields $W_n(\fF)=0$. If $\fF \in \mathcal U_n\setminus\SO$, the exact smooth maximum dominates the strictly positive reference branch. If $\fF \in \GLp\setminus\mathcal U_n$, eq.~\eqref{eq:arguments_normalizedProcrustes_outer_branch_positivity} yields $W_n(\fF)\geq q_n/2>0$. Hence, the final physical energy is globally non-negative and has the exact zero set $\SO$. Moreover,
\begin{equation}\label{eq:arguments_normalizedProcrustes_assembly_coercivity}
	W_n(\fF) \geq \gamma_n \, W^{\mathrm{bar}}(\fF)-\eta_n,
\end{equation}
which proves coercivity for every fixed $n$.\\
Finally, eqs.~\eqref{eq:arguments_normalizedProcrustes_reference_smallness}, \eqref{eq:arguments_normalizedProcrustes_barrier_weight_choice}, and \eqref{eq:arguments_normalizedProcrustes_bulk_estimates} imply that the reference branch converges locally uniformly to zero and that the outer branch converges locally uniformly to $G_0$. Moreover, eq.~\eqref{eq:arguments_normalizedProcrustes_gap_parameters} and the first estimate in eq.~\eqref{eq:arguments_normalizedProcrustes_barrier_weight_choice} yield $\eta_n \rightarrow 0$ and $\delta_n \rightarrow 0$. Since $G_0$ is non-negative, the maximum estimate in eq.~\eqref{eq:normalizedProcrustes_exact_maximum_bounds} therefore implies the locally uniform convergence in eq.~\eqref{eq:normalizedProcrustes_assembly_lift_convergence}, as claimed.

\bibliographystyle{ieeetr}
{\footnotesize\bibliography{literature}}

\end{document}

%% file: commands.tex
\newcommand{\R}{\mathds{R}}

\newcommand{\N}{\mathds{N}}

\DeclareMathOperator{\tr}{tr}

\newcommand{\eps}{\varepsilon}

\newcommand{\fe}{\bm{e}}

\newcommand{\fp}{\bm{p}}
\newcommand{\fq}{\bm{q}}

\newcommand{\fv}{\bm{v}}

\newcommand{\fz}{\bm{z}}

\newcommand{\fA}{\bm{A}}
\newcommand{\fB}{\bm{B}}

\newcommand{\fF}{\bm{F}}

\newcommand{\fH}{\bm{H}}
\newcommand{\fI}{\bm{I}}

\newcommand{\fK}{\bm{K}}

\newcommand{\fM}{\bm{M}}
\newcommand{\fN}{\bm{N}}

\newcommand{\fP}{\bm{P}}
\newcommand{\fQ}{\bm{Q}}
\newcommand{\fR}{\bm{R}}
\newcommand{\fS}{\bm{S}}
\newcommand{\fT}{\bm{T}}
\newcommand{\fU}{\bm{U}}

\newcommand{\fX}{\bm{X}}
\newcommand{\fY}{\bm{Y}}
\newcommand{\fZ}{\bm{Z}}

\newcommand{\fTheta}{\bm{\Theta}}
